\documentclass{article}
\usepackage[utf8x]{inputenc}
\usepackage{float} 
\usepackage[top=2cm,bottom=2cm,left=2.5cm,right=2cm]{geometry}
\usepackage{graphicx}
\graphicspath{ {./images/} }
\usepackage{fancybox} 
\usepackage{lipsum}
\usepackage{graphicx} 
\usepackage{amsthm} 
\usepackage{amsmath}
\usepackage{amssymb}  
\usepackage[linesnumbered,ruled,vlined,noend]{algorithm2e}
\usepackage{enumitem}
\usepackage{tikz}
\usepackage{caption}
\usetikzlibrary{arrows.meta, positioning, shapes.geometric, calc}

\newtheorem{lemma}{Lemma}
\newtheorem{theorem}{Theorem}

\newtheorem*{corollary*}{Corollary}
\newtheorem*{proposition*}{Proposition}
\newtheorem*{theorem*}{Theorem}
\newtheorem{claim}{Claim}
\newtheorem{definition}{Definition}

\newtheorem{remark}{Remark}

\usepackage[protrusion=false]{microtype}
\usepackage[hidelinks]{hyperref}
\hypersetup{
    pdftitle={Time-Memory Lower Bounds in a Generalized Model of Function Inversion},
    pdfauthor={Michael Sieradzki},
    pdfsubject={M.Sc. thesis, Weizmann Institute of Science, May 2026}
}
\title{\bfseries Time-Memory Lower Bounds in a\\
Generalized Model of Function Inversion}

\author{
Michael Sieradzki\\[3pt]
\normalsize Weizmann Institute of Science
}

\date{
    \large\textbf{Master of Science Thesis}\\[6pt]
    \normalsize Supervised by Prof.~Moni Naor\\[3pt]
    May 2026
}
\begin{document}

\maketitle

\begin{abstract}
We study time--memory tradeoffs for inverting functions
\(f\colon[N]\to[N]\) with preprocessing, where \(M\) is the advice
length in bits and \(T\) the number of online queries. For random
functions, Hellman's tables (1980) and Oechslin's rainbow tables
(2003) both achieve \(TM^2=\widetilde{O}(N^2)\).
Although the two schemes rely on similar chain-based techniques,
the precise relationship between them is not immediately apparent.

Barkan, Biham, and Shamir (BBS, 2006) introduced a unified
model that captures both schemes as special cases, along with a broad class of other chain-based algorithms.
For random functions, they established a matching lower bound of
\(TM^2=\widetilde{\Omega}(N^2)\) on the worst-case online time for
every algorithm captured by their model.

As we show, however, several natural schemes fall outside
the BBS model, notably the Fiat--Naor construction (1991), whose chains may bypass certain images.

We generalize the BBS model to capture the Fiat--Naor
construction, along with a broader class of chain-based
algorithms.
We then show that, under explicit assumptions on the online
phase, the BBS lower bound continues to hold even in this
generalized model.
A central ingredient of our proof is a connection between
collisions in chain-based algorithms and those in a
balls-and-bins process.

\end{abstract}

\section{Introduction}\label{sec:introduction}

In the function inversion problem, we are given oracle access to a
function $f\colon [N]\to [N]$ and a challenge $y\in f([N])$.
The goal is to find any $x\in [N]$ such that $f(x)=y$.
The inversion proceeds in two phases: a preprocessing phase followed by an online phase. In the preprocessing phase, the algorithm may perform unbounded computation, querying $f$ arbitrarily, to produce an advice string of $M$ bits. The online phase then receives the preprocessing advice and a challenge \(y=f(x)\) for a uniformly random \(x\in[N]\), and its task is to output some
\(x'\in[N]\) such that \(f(x')=y\). The complexity of such algorithms is measured by the advice length $M$ in bits and the number of oracle queries $T$ made during the online phase.

Hellman initiated the study of time-memory tradeoffs for function inversion in 1980~\cite{Hellman80}, giving a non-trivial algorithm for inverting a uniformly random function. At a high level, the construction builds several tables of chains generated by iterating $f$, with each table covering only a small part of the outputs. Under heuristic independence assumptions, his scheme achieves the tradeoff $TM^2=\widetilde{O}(N^2)$.
\begin{remark}
Throughout the thesis, \(\widetilde{O}\), \(\widetilde{\Omega}\),
and \(\widetilde{\Theta}\) hide factors polylogarithmic in \(N\).
\end{remark}

Fiat and Naor~\cite{FiatNaor} gave a rigorous tradeoff for function inversion, removing the heuristic randomness assumptions underlying Hellman's analysis. Their construction also extends beyond uniformly random functions: it handles arbitrary $f$, with a worst-case tradeoff of $TM^3=\widetilde{O}(N^3)$. In the random-function setting, it recovers the Hellman-type tradeoff $TM^2=\widetilde{O}(N^2)$ rigorously. 
Fiat-Naor-type inversion is also used in later work: De, Trevisan, and Tulsiani~\cite{DTT} study inversion of only an \(\varepsilon\)-fraction of the inputs, while Mazor and Pass~\cite{MazorPass} and Hirahara, Ilango and Williams~\cite{HiraharaIW24} used the Fiat-Naor construction to obtain circuits for inverting worst-case functions.

Oechslin~\cite{rainbow} introduced Rainbow tables, which achieve the same
asymptotic bounds as Hellman's scheme with improved practical efficiency and
are widely used in practical cryptanalysis.

A natural question is whether these tradeoffs are optimal. Yao~\cite{Yao1990} gave the first lower bound, showing that any algorithm with $M$ bits of advice and $T$ online oracle queries must satisfy $TM=\widetilde{\Omega}(N)$. Thus, in the balanced regime $T=M$, Yao's bound implies only $T=M=\widetilde{\Omega}(N^{1/2})$, whereas Hellman's construction achieves $T=M=\widetilde{O}(N^{2/3})$, leaving a substantial gap. Yao also showed that for permutations, this lower bound is essentially tight, as Hellman's construction (with slight modifications) achieves $TM=\widetilde{O}(N)$.

For over three decades, there has been no substantial progress on the general time-memory tradeoff for function inversion. Corrigan-Gibbs and Kogan~\cite{CGK} provided evidence for this difficulty, showing that even in a restricted setting (where all online queries are chosen before seeing the oracle answers), improving Yao's $TM = \widetilde{\Omega}(N)$ lower bound would already imply new circuit lower bounds.

A different line of progress was obtained by Barkan, Biham, and Shamir~\cite{BBS} (BBS henceforth) who introduced a unified framework for inverting uniformly random functions that captures many known tradeoff algorithms, including Hellman's scheme and the rainbow-table method. Within this framework, they showed that Hellman's tradeoff is optimal up to polylogarithmic factors, establishing a lower bound of $TM^2=\widetilde{\Omega}(N^2)$ for any scheme captured by their model.

While the BBS model includes Hellman tables, rainbow tables,
and many variants, it does not capture the full Fiat--Naor
construction, as follows from our analysis in
Appendix~\ref{appendix:bbs-heavy-output}.

In this thesis, we introduce a generalization of the BBS framework that captures the Fiat--Naor construction, along with a broader class of chain-based algorithms. We show that, for uniformly random functions and under explicit assumptions on the online phase, the BBS lower bound continues to hold in this more general setting. Moreover, while the original BBS lower bound concerns worst-case online time, our result holds for the average online time over a random challenge; see Section~\ref{sec:main-result}.

\subsection{Background on the BBS Framework}\label{sec:background}

We now recall the BBS framework in more detail. Its central concept is the
\emph{hidden state}. BBS observed that despite their apparent differences, Hellman's scheme, rainbow tables, and many other constructions all share a common structure: all build chains in which, at each step, the next oracle query is determined jointly by the previous oracle response and an internal state maintained by the chain-generating algorithm. This state may encode any information the chain generator carries forward from one step to the next, beyond what is available from the oracle output itself. In Hellman's scheme the hidden state records the table index and remains constant along the chain (see Figure~\ref{fig:Hellman scheme}); in a rainbow table it records the current position within the chain and advances at every step (see Figure~\ref{fig:Rainbow table}).
\begin{figure}[ht]
  \centering

  \begin{minipage}[t]{0.49\linewidth}
    \centering
    \begin{tikzpicture}[x=0.70cm,y=0.95cm, scale=0.6, transform shape, every node/.style={font=\small}]
      \def\Crt{12} 

      \path[use as bounding box] (0,0) rectangle (\Crt+1,10.2);

      \tikzset{
        rlink/.style={circle, draw, thick, minimum size=6.2mm, inner sep=0pt, fill=white},
        colS/.style={fill=blue!18},
        colSmone/.style={fill=teal!18},
        colSmtwo/.style={fill=orange!20},
        colOne/.style={fill=red!16},
        edge/.style={thick, black!45, ->, >=stealth},
        box/.style={rounded corners, thick, dashed},
      }

      \pgfmathsetmacro{\xS}{1}
      \pgfmathsetmacro{\xSmone}{3}
      \pgfmathsetmacro{\xSmtwo}{5.5}
      \pgfmathsetmacro{\xmid}{(\xSmtwo+\Crt)/2}

      \draw[box] (0.3,0.05) rectangle (\Crt+0.7,10.2);

      \node[font=\Large\bfseries\boldmath, inner sep=1.5pt, fill=white, text=blue!65!black] at (\xS,10.5) {$1$};
      \node[font=\Large\bfseries\boldmath, inner sep=1.5pt, fill=white, text=teal!65!black] at (\xSmone,10.5) {$2$};
      \node[font=\Large\bfseries\boldmath, inner sep=1.5pt, fill=white, text=orange!70!black] at (\xSmtwo,10.5) {$3$};
      \node[font=\Large\bfseries\boldmath, inner sep=1.5pt, fill=white] at (\xmid,10.5) {$\cdots$};
      \node[font=\Large\bfseries\boldmath, inner sep=1.5pt, fill=white, text=red!65!black] at (\Crt,10.5) {$S$};

      \newcommand{\rchain}[2]{%
        \pgfmathsetmacro{\yy}{#1}

        \node[rlink, colS] (r#2a) at (\xS,\yy) {};
        \node[rlink, colSmone] (r#2b) at (\xSmone,\yy) {};
        \node[rlink, colSmtwo] (r#2c) at (\xSmtwo,\yy) {};
        \node[rlink, colOne] (r#2d) at (\Crt,\yy) {};
        \coordinate (rmid#2) at (\xmid,\yy);

        \draw[edge] (r#2a) -- (r#2b);
        \draw[edge] (r#2b) -- (r#2c);
        \draw[edge] (r#2c) -- (rmid#2);
        \draw[edge] (rmid#2) -- (r#2d);
        \node[font=\large, inner sep=1pt, fill=white] at (rmid#2) {$\cdots$};
      }

      \newcommand{\rchainmerge}[3]{%
        \pgfmathsetmacro{\yTop}{#1}
        \pgfmathsetmacro{\yBot}{#2}

        \node[rlink, colS] (r#3ta) at (\xS,\yTop) {};
        \node[rlink, colSmone] (r#3tb) at (\xSmone,\yTop) {};
        \node[rlink, colSmtwo] (r#3tc) at (\xSmtwo,\yTop) {};
        \node[rlink, colOne] (r#3td) at (\Crt,\yTop) {};
        \coordinate (r#3tm) at (\xmid,\yTop);

        \draw[edge] (r#3ta) -- (r#3tb);
        \draw[edge] (r#3tb) -- (r#3tc);
        \draw[edge] (r#3tc) -- (r#3tm);
        \draw[edge] (r#3tm) -- (r#3td);
        \node[font=\large, inner sep=1pt, fill=white] at (r#3tm) {$\cdots$};

        \node[rlink, colS] (r#3ba) at (\xS,\yBot) {};
        \node[rlink, colSmone] (r#3bb) at (\xSmone,\yBot) {};
        \draw[edge] (r#3ba) -- (r#3bb);
        \draw[edge] (r#3bb) to[out=22,in=-155] (r#3tc);
      }

      \rchain{9.1}{1}
      \rchainmerge{7.9}{6.7}{2}
      \node[font=\LARGE, inner sep=2pt, fill=white, minimum width=1.4em, align=center] at (\xmid,4.5)
        {\hbox to 1.4em{\hss$\vdots$\hss}};
      \rchain{2}{4}
      \rchain{0.8}{5}

    \end{tikzpicture}

    \captionof{figure}{Rainbow Table: the state encodes the rainbow color}\label{fig:Rainbow table}
  \end{minipage}
  \hfill
  \begin{minipage}[t]{0.49\linewidth}
    \centering
    \begin{tikzpicture}[x=0.70cm,y=0.95cm, scale=0.6, transform shape, every node/.style={font=\small}]
      \def\W{12}

      \path[use as bounding box] (0,0) rectangle (\W+1,10.2);

      \tikzset{
        outer/.style={rounded corners, thick, dashed},
        inner/.style={rounded corners, thick, dashed},
        tnode/.style={circle, draw, thick, minimum size=6.2mm, inner sep=0pt},
        edge/.style={thick, black!45, ->, >=stealth},
        colS/.style={fill=blue!18},
        colSmone/.style={fill=teal!18},
        colSmtwo/.style={fill=orange!20},
        colOne/.style={fill=red!16},
      }

      \draw[outer] (0.3,0.05) rectangle (\W+0.7,10.2);

      \newcommand{\statetable}[4]{%

        \pgfmathsetmacro{\yy}{#1}

        \path[#3, fill opacity=0.18] (0.6,\yy-1.35) rectangle (\W+0.4,\yy+1.35);
        \draw[inner] (0.6,\yy-1.35) rectangle (\W+0.4,\yy+1.35);

        \node[font=\Large\bfseries\boldmath, text=black, anchor=east] at (0.25,\yy) {\textcolor{black}{#2}};

        \pgfmathsetmacro{\xA}{1.6}
        \pgfmathsetmacro{\xB}{3.8}
        \pgfmathsetmacro{\xC}{6.0}
        \pgfmathsetmacro{\xMid}{8.6}

        \pgfmathsetmacro{\yTop}{\yy+0.95}
        \pgfmathsetmacro{\xEndTop}{\W}
        \node[tnode, #3] (t#4ta) at (\xA,\yTop) {};
        \node[tnode, #3] (t#4tb) at (\xB,\yTop) {};
        \node[tnode, #3] (t#4tc) at (\xC,\yTop) {};
        \coordinate (t#4tm) at (\xMid,\yTop);
        \node[tnode, #3] (t#4td) at (\xEndTop,\yTop) {};
        \draw[edge] (t#4ta) -- (t#4tb);
        \draw[edge] (t#4tb) -- (t#4tc);
        \draw[edge] (t#4tc) -- (t#4tm);
        \draw[edge] (t#4tm) -- (t#4td);
        \node[font=\large, inner sep=1pt, fill=white] at (t#4tm) {$\cdots$};

        \pgfmathsetmacro{\yBot}{\yy-0.95}
        \pgfmathsetmacro{\xEndBot}{\W-0.9}
        \node[tnode, #3] (t#4ba) at (\xA,\yBot) {};
        \node[tnode, #3] (t#4bb) at (\xB,\yBot) {};
        \node[tnode, #3] (t#4bc) at (\xC,\yBot) {};
        \coordinate (t#4bm) at (\xMid,\yBot);
        \node[tnode, #3] (t#4bd) at (\xEndBot,\yBot) {};
        \draw[edge] (t#4ba) -- (t#4bb);
        \draw[edge] (t#4bb) -- (t#4bc);
        \draw[edge] (t#4bc) -- (t#4bm);
        \draw[edge] (t#4bm) -- (t#4bd);
        \node[font=\large, inner sep=1pt, fill=white] at (t#4bm) {$\cdots$};

        \node[font=\Large, inner sep=2pt, fill=white, minimum width=1.4em, align=center] at (\xMid,\yy)
          {\hbox to 1.4em{\hss$\vdots$\hss}};
      }

      \newcommand{\statetablemerge}[4]{%

        \pgfmathsetmacro{\yy}{#1}

        \path[#3, fill opacity=0.18] (0.6,\yy-1.35) rectangle (\W+0.4,\yy+1.35);
        \draw[inner] (0.6,\yy-1.35) rectangle (\W+0.4,\yy+1.35);

        \node[font=\Large\bfseries\boldmath, text=black, anchor=east] at (0.25,\yy) {\textcolor{black}{#2}};

        \pgfmathsetmacro{\xA}{1.6}
        \pgfmathsetmacro{\xB}{3.8}
        \pgfmathsetmacro{\xC}{6.0}
        \pgfmathsetmacro{\xMid}{8.6}

        \pgfmathsetmacro{\yTop}{\yy+0.95}
        \pgfmathsetmacro{\xEndTop}{\W}
        \node[tnode, #3] (t#4ta) at (\xA,\yTop) {};
        \node[tnode, #3] (t#4tb) at (\xB,\yTop) {};
        \node[tnode, #3] (t#4tc) at (\xC,\yTop) {};
        \coordinate (t#4tm) at (\xMid,\yTop);
        \node[tnode, #3] (t#4td) at (\xEndTop,\yTop) {};
        \draw[edge] (t#4ta) -- (t#4tb);
        \draw[edge] (t#4tb) -- (t#4tc);
        \draw[edge] (t#4tc) -- (t#4tm);
        \draw[edge] (t#4tm) -- (t#4td);
        \node[font=\large, inner sep=1pt, fill=white] at (t#4tm) {$\cdots$};

        \pgfmathsetmacro{\yBot}{\yy-0.95}
        \node[tnode, #3] (t#4ba) at (\xA,\yBot) {};
        \node[tnode, #3] (t#4bb) at (\xB,\yBot) {};
        \draw[edge] (t#4ba) -- (t#4bb);
        \draw[edge] (t#4bb) to[out=22,in=-155] (t#4tc);

        \node[font=\Large, inner sep=2pt, fill=white, minimum width=1.4em, align=center] at (\xMid,\yy)
          {\hbox to 1.4em{\hss$\vdots$\hss}};
      }

      \statetable{8.5}{\textcolor{blue!65!black}{$1$}}{colS}{1}
      \statetablemerge{5.5}{\textcolor{teal!65!black}{$2$}}{colSmone}{2}

      \node[font=\Large, inner sep=2pt, fill=white, minimum width=1.4em, align=center] at (6.5,3.7)
        {\hbox to 1.4em{\hss$\vdots$\hss}};

      \statetable{1.6}{\textcolor{red!65!black}{$S$}}{colOne}{3}

    \end{tikzpicture}
    \captionof{figure}{Hellman scheme: the state encodes the table index.}\label{fig:Hellman scheme}
  \end{minipage}
\end{figure}

BBS interpret the chains generated during preprocessing as paths in a directed graph, called the \emph{stateful random graph}. The nodes of this graph are pairs $(y,s)\in[N]\times[S]$, each with a single outgoing edge where $S$ is the number of hidden states. Specifically, a node $(y_i,s_i)$ transitions to $(y_{i+1},s_{i+1})$, where $x_i$ and $s_{i+1}$ are deterministically computed from $(y_i,s_i)$, and then $y_{i+1}=f(x_i)$ is obtained as the oracle answer. From this point on we use the terms chain and path interchangeably.

In the BBS framework, the preprocessing phase chooses a collection of \(M\) such paths, specified by their starting points and endpoints. An image \(y\in[N]\) can be inverted through this collection only if it is \emph{covered}, meaning that \(y\) appears
on one of these paths. Thus, the coverage is the number of
distinct images covered by the \(M\) paths.

The main obstacle to achieve a large coverage is the occurrence of \emph{collisions}. Since each node in the stateful random graph has a single outgoing edge, once two paths reach the same node $(y,s)$, their subsequent evolution is identical; we call such an event a \emph{collision}. The stateful random graph is finite therefore collisions must occur. Each collision thus merges two paths into one, and from the point of collision onward only one of them can contribute new output values. Once $M$ such collisions have occurred, each of the at most M chains has either merged or stopped contributing to the coverage. The quality of a scheme is therefore largely determined by how many distinct outputs can be covered by the paths before the $M$-th collision takes place.

As intuition for the effect of collisions, it is useful to compare how the best known tradeoffs change with the collision structure of \(f\). When $f$ is a permutation, distinct queries never collide, and Hellman's algorithm matches Yao's lower bound $TM = \Omega(N)$. For a uniformly random function, Hellman's upper bound is $TM^2 = \widetilde{O}(N^2)$, giving $T = M = \widetilde{O}(N^{2/3})$. When $f$ is arbitrary, many domain elements might map (therefore collide) to the same output, and the best upper bound, due to Fiat-Naor, is $TM^3 = \widetilde{O}(N^3)$, giving $T = M = \widetilde{O}(N^{3/4})$.

The hidden state is precisely what enables current constructions to avoid collisions. Let $S$ be the total number of states used by the scheme. By enlarging the node set of the stateful random graph from $[N]$ to $[N] \times [S]$, the hidden state reduces the probability of collisions: two paths collide only when \emph{both} the output value $y$ \emph{and} the state $s$ coincide, rather than $y$ alone. The larger state space thus allows a given collection of chains to cover more distinct outputs before collisions exhaust the available paths.

However, a large number of hidden states can also be costly. While hidden states help the preprocessing phase avoid collisions, in the BBS online-time analysis they translate into an additional multiplicative factor of \(S\) in the online running time.

Within this framework, BBS prove that, for an overwhelming majority of functions
\(f\), the number of distinct outputs covered by \(M\) chains using \(S\) states is at most \(\widetilde{O}(\sqrt{NSM})\). This coverage upper bound is
then converted into a lower bound on the number of states $S$ needed to cover a constant fraction of the output space.

This state lower bound is still a statement about preprocessing: even with unbounded computation, the preprocessing phase cannot choose \(M\) chains with small state space that cover too many outputs. The online phase enters only in the next step, where BBS impose assumptions on the behavior of the online algorithm in order to convert the state-space lower bound into a lower bound on online running time.

Under the assumptions on the behavior of the online phase, which we revisit in Section~\ref{sec:time-lowerbound}, BBS further derive a lower bound on the worst-case time complexity:
\[
T = \widetilde{\Omega}\!\left(\frac{N^2}{M^2}\right),
\]
for schemes that succeed with probability at least one half.

\subsection{The Fiat-Naor contribution}\label{sec:Fiat-Naor}
The original Hellman construction for inverting a function $f\colon [N]\to[N]$ relies on heuristic randomness assumptions, such as treating $f$ and the functions obtained by modifying its outputs as independent random functions. The Fiat-Naor construction makes this approach rigorous and extends it beyond the random-function setting: it replaces the heuristic random functions with explicit \(k\)-wise independent families, and introduces additional machinery to handle arbitrary functions. Although the Fiat-Naor construction is a single unified scheme that works for every function, for the clarity of exposition, we present the construction in two stages. In the first (\textup{FN1}, Section~\ref{sec:FN1}), we describe the rigorous implementation of the Hellman scheme under the assumption that $f$ is a uniformly random function. In the second (\textup{FN2}, Section~\ref{FN2}), we describe the additional machinery needed to remove the assumption that \(f\) is uniformly random and handle arbitrary functions.

\subsubsection{FN1: Rigorous Hellman-type construction for random functions}\label{sec:FN1}

Assume $f\colon [N]\to[N]$ is a uniformly random function. The basic idea, due to Hellman, is to precompute $M$ chains by iterating $f$ from randomly chosen starting points for $t$ steps each, storing only the starting and ending points. The goal is to cover as many outputs of $f$ as possible within these chains, so that a given challenge is likely to lie on some stored chain.

However, when all chains iterate the same function $f$, any collision causes the affected chains to merge, severely limiting coverage. To mitigate this, Hellman partitions the chains into $S$ tables, each iterating a slightly modified version of $f$, under the heuristic assumption that these modified functions behave like independent random functions.

Fiat and Naor made the assumptions rigorous by defining each table's transition function as $h_s(x) = g_s(f(x))$, where the functions $g_1,\dots,g_S$ are drawn from a $k$-wise independent family (with $k$ on the order of the chain length) and are pairwise independent across tables. This replaces Hellman's heuristic assumption with a provable guarantee: for the purpose of the analysis, chains within a table behave as under a truly random function, and chains in different tables are independent. The resulting trade-off is $T\cdot M^2 = \widetilde O(N^2)$, matching Hellman's curve with a complete proof.

\subsubsection{FN2: Extension to worst-case functions}\label{FN2}

When \(f\) is chosen uniformly at random, preimage sizes are typically small, and therefore collisions within a table remain relatively limited. For an arbitrary function, however, some outputs may have very large preimage sets, which we call \emph{heavy outputs}. These increase the probability that two distinct inputs map to the same output under $f$, and hence also collide under the transition function $h$.
To handle this, Fiat and Naor introduce an auxiliary lookup table $\mathcal{M}_{\mathrm{aux}}$, constructed during preprocessing by sampling $\widetilde{O}(M)$ random domain elements and storing pairs $\langle x, f(x)\rangle$. Outputs with large preimage sets are likely to appear in $\mathcal{M}_{\mathrm{aux}}$, and can therefore be detected while constructing the chains. 

Next, each \(g_s\) is extended to take a retry index:
\(g_s:[N]\times[N]\to[N]\).  Since the Fiat--Naor chain transitions are
naturally described as input-to-input, the bypass procedure is
anchored at the first query that led to the heavy output. If this query is \(x\), the
modified transition evaluates
\[
    g_s(x,1), g_s(x,2), \ldots
\]
in sequence until it finds the first \(j\) for which \(f(g_s(x,j))\) is not
among the heavy outputs stored in \(\mathcal{M}_{\mathrm{aux}}\), and we denote
the resulting value by \(g_s^\ast(x)=g_s(x,j)\).

Thus, if \(i\) is the current step along the chain, the transition is
\(x_{i+1}=h_s(x_i)=g_s^*(f(x_i))\). By construction, the next point
\(x_{i+1}\) has image \(f(x_{i+1})\) not among the heavy outputs stored in
\(\mathcal{M}_{\mathrm{aux}}\).

This mechanism reduces the effective collision probability, yielding a worst-case tradeoff of
\(T \cdot M^3 = \widetilde{O}(N^3)\).

\subsection{Motivation}
Our long-term goal is to obtain stronger time--memory lower
bounds for function inversion. A natural approach toward this
goal is to extend the BBS analysis to families of functions
for which the Fiat--Naor construction exhibits its worst-case
tradeoff of \(TM^3=\widetilde{O}(N^3)\).

However, pursuing this approach reveals a limitation of the
BBS framework. As we demonstrate in
Appendix~\ref{appendix:bbs-heavy-output}, applying the BBS
analysis to certain distributions over functions yields lower
bounds that contradict the Fiat--Naor upper bound. This is
possible only because the Fiat--Naor construction, despite
being fundamentally chain-based, lies outside the original BBS
model. Such bounds therefore reflect a limitation of the framework
rather than a genuine barrier to inversion.

This motivates extending the BBS framework to capture
Fiat--Naor and other natural chain-based algorithms. However,
once the model is generalized, it is no longer clear
whether even the original BBS lower bound continues to
hold for random functions.

As a first step toward our long-term goal, we therefore ask:
\emph{can we extend the BBS framework to a broader class of algorithms that includes Fiat--Naor and still obtain
the same lower bound for uniformly random functions?}

\subsection{Main Result}\label{sec:main-result}

In this work we carry out the generalization motivated above. We introduce a generalized BBS model of inversion algorithms and show in Section~\ref{sec:Fiat-Naor in the generalized model} that the Fiat--Naor scheme can be realized within it. The main technical contribution is to prove that, for uniformly random functions, the BBS worst-case online-time lower bound has an average-case analogue in this more flexible model. The online-phase assumptions needed for this statement are adapted to our setting and made explicit in Section~\ref{sec:time-lowerbound}.
Thus, for every fixed scheme captured by our model, with overwhelming
probability over \(f\), if the scheme satisfies the online assumptions
and inverts a constant fraction of the images, then its average-case
online time is
\[
    T=\Omega\!\left(\frac{N^2}{M^2}\right).
\]
Here the average is over challenges \(y=f(x)\) for uniform \(x\in[N]\).

Finally, we discuss candidate non-uniform function distributions as possible starting points for future lower bounds approaching the Fiat--Naor time-memory tradeoff.

\section{The Model}\label{sec:The Model}
We define the model for black-box inversion of a function \(f:[N]\to[N]\).
In the lower-bound analysis, \(f\) will be sampled uniformly at random. The
algorithm first fixes a scheme independently of \(f\), and then uses this scheme
in two phases: a preprocessing phase and an online phase.
\paragraph{Parameter regime.}
We let the preprocessing advice have size \(M=N^\alpha\) bits, for a fixed
\(0<\alpha<1\). The total number of hidden states is denoted by \(S=S(N)\),
defined below, and we assume \(\log S=o(M)\).

\subsection{Schemes and preprocessing}

The preprocessing phase is allowed unbounded computation and queries to \(f\).
Its goal is to construct an auxiliary memory \(\mathcal{M}_{\mathrm{aux}}\) that may depend on $f$ arbitrarily, and a collection of \emph{chains}.

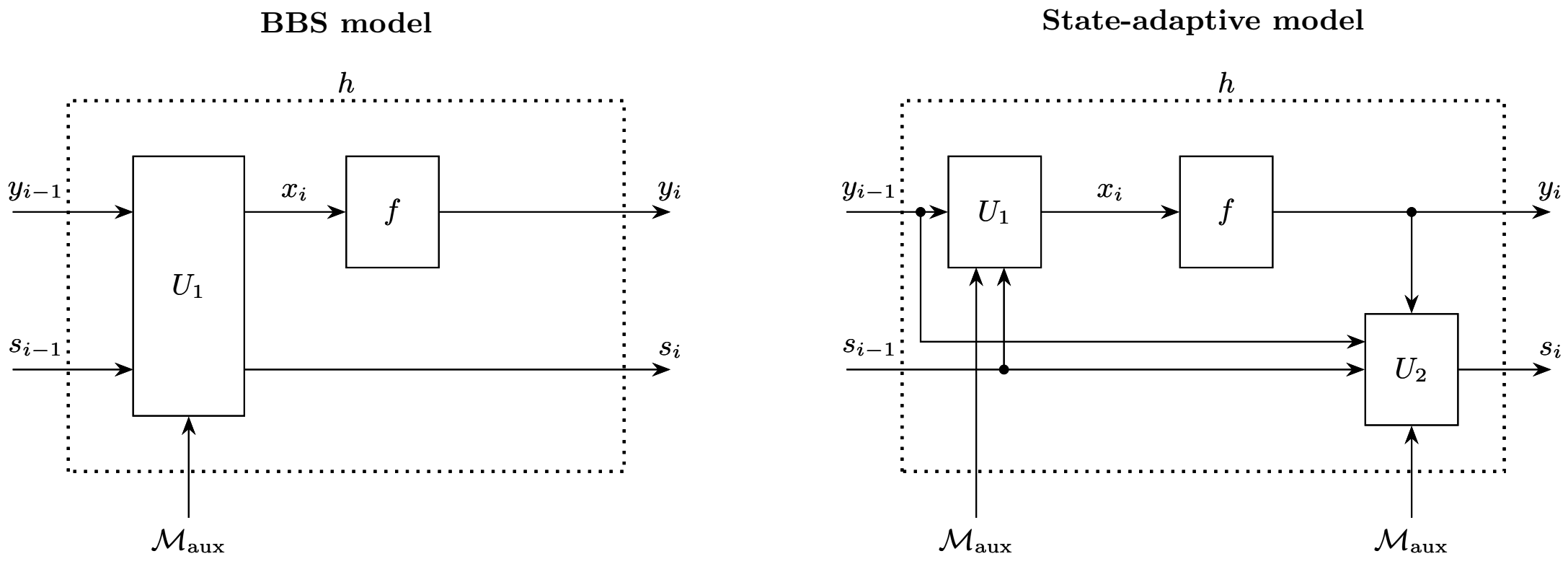
\begin{figure}[ht]
  \centering
  \begin{tikzpicture}[>=Stealth, every node/.style={font=\small}, scale=0.85, transform shape]
    \newcommand{\oldmodelblock}[5]{%
      \begin{scope}[shift={(#1,0)}]
        \draw[dotted, thick] (0,0) rectangle (6,4);
        \node at (3,4.2) {$h$};

        \node[draw, rectangle, minimum width=1.2cm, minimum height=2.8cm] (Uold) at (1.3,2.0) {$U_1$};
        \node[draw, rectangle, minimum width=1cm, minimum height=1.2cm] (fold) at (3.5,2.8) {$f$};
        \coordinate (UoldIn) at (0.7,2.8);
        \coordinate (UoldOut) at (1.9,2.8);
        \coordinate (UoldSIn) at (0.7,1.1);
        \coordinate (UoldSOut) at (1.9,1.1);

        \draw[->] (-0.6,2.8) node[above, xshift=0.25cm] {#2} -- (UoldIn);
        \draw[->] (UoldOut) -- node[midway,above] {$x_i$} (fold.west);
        \draw[->] (fold.east) -- (6.5,2.8) node[above] {#3};

        \draw[->] (-0.6,1.1) node[above, xshift=0.25cm] {#4} -- (UoldSIn);
        \draw[->] (UoldSOut) -- (6.5,1.1) node[above] {#5};

        \draw[->] (1.3,-0.5) node[below] {$\mathcal{M}_{\text{aux}}$} -- (Uold.south);
      \end{scope}
    }

    \newcommand{\transitionblock}[7]{%
      \begin{scope}[shift={(#1,0)}]
        \draw[dotted, thick] (0,0) rectangle (6.5,4);
        \node at (3.5,4.2) {$h$};

        \node[draw, rectangle, minimum width=1cm, minimum height=1.2cm] (Uone#7) at (1,2.8) {$U_1$};
        \node[draw, rectangle, minimum width=1cm, minimum height=1.2cm] (f#7) at (3.5,2.8) {$f$};
        \node[draw, rectangle, minimum width=1cm, minimum height=1.2cm] (Utwo#7) at (5.5,1.1) {$U_2$}; 
        \coordinate (yinbranch#7) at (0.2,2.8);
        \coordinate (yroute#7) at (0.2,1.4);
        \coordinate (ybranch#7) at (5.5,2.8);
        \coordinate (sbranch) at (1.1,1.1);

        \draw[->] (-0.6,2.8) node[above, xshift=0.25cm] {#2} -- (Uone#7.west);
        \draw[->] (Uone#7.east) -- node[midway,above] {#6} (f#7.west);
        \draw[->] (f#7.east) --  (7,2.8) node[above] {#3};
        \draw[->] (yinbranch#7) -- (yroute#7) --(5,1.4);

        \draw[->] (ybranch#7) -- (Utwo#7.north);

        \draw[->] (-0.6,1.1) node[above, xshift=0.25cm] {#4} -- (Utwo#7.west);
        \draw[->] (Utwo#7.east) -- ++(1,0) node[above] {#5};
        \draw[->] (sbranch) -- (1.1,2.2);

        \draw[->] (0.8,-0.5) node[below] {$\mathcal{M}_{\text{aux}}$} -- ++(0,2.7);
        \draw[->] (5.5,-0.5) node[below] {$\mathcal{M}_{\text{aux}}$} -- (Utwo#7.south);

        \fill (sbranch) circle (1.5pt);
        \fill (ybranch#7) circle (1.5pt);
        \fill (yinbranch#7) circle (1.5pt);
      \end{scope}
    }

    \oldmodelblock{0}{$y_{i-1}$}{$y_i$}{$s_{i-1}$}{$s_i$}
    \transitionblock{9.0}{$y_{i-1}$}{$y_i$}{$s_{i-1}$}{$s_i$}{$x_i$}{B}

    \oldmodelblock{0}{$y_{i-1}$}{$y_i$}{$s_{i-1}$}{$s_i$}
    \transitionblock{9.0}{$y_{i-1}$}{$y_i$}{$s_{i-1}$}{$s_i$}{$x_i$}{B}

    \node[font=\small\bfseries] at (3,4.85) {BBS model};
    \node[font=\small\bfseries] at (12.25,4.85) {State-adaptive model};

  \end{tikzpicture}
  \caption{Comparison of transition models: \textbf{Left:} the BBS model,
where the state $s_i$ is determined before the oracle answer $y_i$.
\textbf{Right:} our generalized model, where the state $s_i$ is determined after
observing the oracle answer $y_i$.}
  \label{fig:new-model vs old-model}
\end{figure}

A chain is a sequence of consecutive oracle queries to \(f\), where each query is determined by the previous oracle response and the previous \emph{hidden state}, namely internal information carried along the chain that influences its evolution. The transition between links in the chain is governed by two deterministic functions fixed by the scheme, a query function $U_1$ and a state update function $U_2$, which together with \(f\) and  \(\mathcal{M}_{\mathrm{aux}}\) define a transition function \(h\). Each link in the chain is the transition from a previous output-state pair \((y_{i-1},s_{i-1})\in[N]\times[S]\) to a new pair \((y_i,s_i)\), given by
\[
    x_i = U_1(s_{i-1}, y_{i-1}, \mathcal{M}_{\mathrm{aux}}), \qquad y_i = f(x_i), \qquad s_i = U_2(s_{i-1}, y_{i-1}, y_i, \mathcal{M}_{\mathrm{aux}}),
\]
so that $(y_i, s_i) = h(y_{i-1}, s_{i-1})$ (see Figure~\ref{fig:new-model vs old-model}, right). 

Since \(U_1\), \(U_2\), \(f\), and \(\mathcal{M}_{\mathrm{aux}}\) are fixed once chosen, each transition is completely determined by the previous output-state pair. Hence the path generated from \((y_0,s_0)\) is determined by the starting point
alone, while the stored chain is determined by this starting point
together with its endpoint.

Accordingly, the preprocessing phase outputs an advice string
\[
    \tau=(\mathcal{M}_{\mathrm{aux}},SP,EP)
\]
of \(M\) bits, where \(SP\) is the set of stored starting points and \(EP\) is the corresponding set of endpoints. Since each stored chain must be represented in the advice, the number of stored chains is at most \(M\). The collection of these chains is called the \emph{array}. 

The \emph{coverage} of the array is the number of distinct images \(y\in[N]\) that appear along these chains. Later we refine this notion to relevant coverage, which counts only occurrences whose states are relevant to the online search.

\begin{figure}[ht]
  \centering
  \begin{tikzpicture}[>=Stealth, every node/.style={font=\small}, scale=0.72, transform shape]
    \newcommand{\transitionblock}[7]{%
      \begin{scope}[shift={(#1,0)}]
        \draw[dotted, thick] (0,0) rectangle (6,4);
        \node at (3,4.2) {$h$};

        \node[draw, rectangle, minimum width=1cm, minimum height=1.2cm] (Uone#7) at (1,2.8) {$U_1$};
        \node[draw, rectangle, minimum width=1cm, minimum height=1.2cm] (f#7) at (3.0,2.8) {$f$};
        \node[draw, rectangle, minimum width=1cm, minimum height=1.2cm] (Utwo#7) at (4.5,1.1) {$U_2$}; 
        \coordinate (yinbranch#7) at (0.2,2.8);
        \coordinate (yroute#7) at (0.2,1.4);
        \coordinate (ybranch#7) at (4.5,2.8);
        \coordinate (sbranch) at (1.1,1.1);

        \draw[->] (-0.6,2.8) node[above, xshift=0.25cm] {#2} -- (Uone#7.west);
        \draw[->] (Uone#7.east) -- node[midway,above] {#6} (f#7.west);
        \draw[->] (f#7.east) -- (6,2.8);
        \draw[->] (yinbranch#7) -- (yroute#7) -- (4,1.4);

        \draw[->] (ybranch#7)node[above] {#3} -- (Utwo#7.north);

        \draw[->] (-0.6,1.1) node[above, xshift=0.25cm] {#4} -- (Utwo#7.west);
        \draw[->] (Utwo#7.east) -- ++(1,0) node[above,midway] {#5};
        \draw[->] (sbranch) -- (1.1,2.2);

        \draw[->] (0.8,-0.5) node[below] {$\mathcal{M}_{\text{aux}}$} -- ++(0,2.7);
        \draw[->] (4.5,-0.5) node[below] {$\mathcal{M}_{\text{aux}}$} -- (Utwo#7.south);

        \fill (sbranch) circle (1.5pt);
        \fill (ybranch#7) circle (1.5pt);
        \fill (yinbranch#7) circle (1.5pt);
      \end{scope}
    }

    \transitionblock{-4}{$y_{0}$}{$y_1$}{$s_{0}$}{$s_1$}{$x_1$}{A}
    \transitionblock{2.6}{$y_1$}{$y_{2}$}{$s_1$}{$s_{2}$}{$x_{2}$}{B}
    \node[font=\LARGE] at (9.6,2.0) {$\hdots$};
    \transitionblock{10.6}{$y_{i-1}$}{$y_{i}$}{$s_{i-1}$}{$s_{i}$}{$x_{i}$}{C}
  \end{tikzpicture}
  \caption{A chain in the new model(a path in the stateful random graph)}
  \label{fig:chain}
\end{figure}
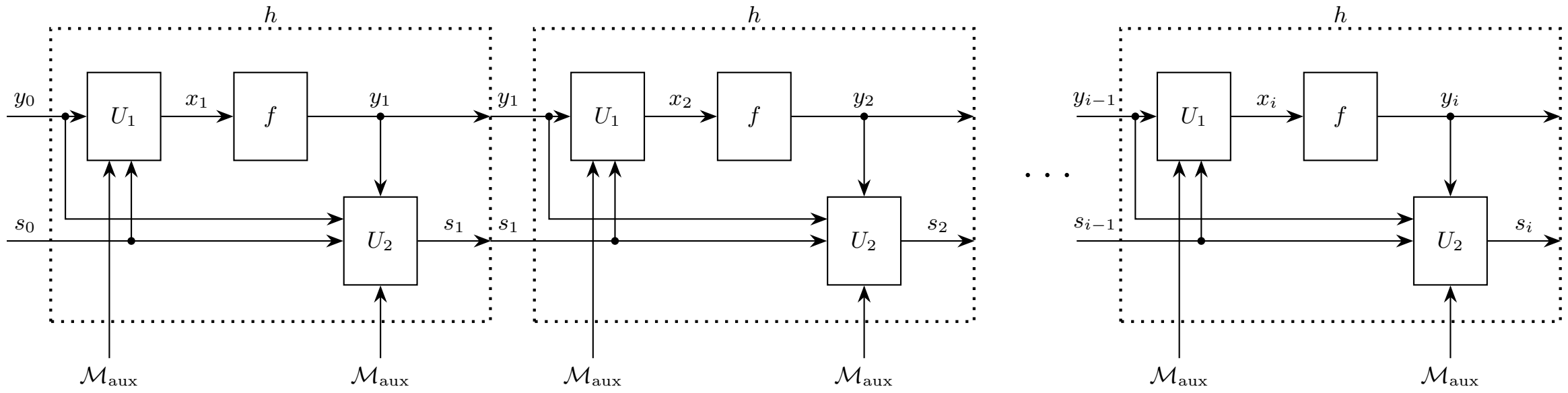

\subsection{Online Phase}

The online algorithm receives the advice string
\(\tau=(\mathcal{M}_{\mathrm{aux}},SP,EP)\) from preprocessing, which together
with \(f\) defines the array, and a challenge \(y=f(x)\), where \(x\in[N]\) is
chosen uniformly at random. Its goal is to find a preimage \(x'\in[N]\) such
that \(f(x')=y\).

Before the chain-based search, we first allow a preliminary direct-inversion
stage, in which the online algorithm may use the advice arbitrarily and make
\(O(1)\) oracle queries.

In the chain-based search, if the online algorithm finds a state \(s\) such that \((y,s)\) appears in the
array, it can continue the path from \((y,s)\) using the transition function
\(h\) until reaching a stored endpoint. Once such an endpoint is reached, the
algorithm can restart from the corresponding stored starting point and
reconstruct the chain, thereby finding a preimage \(x'\) such that \(f(x')=y\).

The difficulty is that the online algorithm does not know which, if any, state
\(s\) makes \((y,s)\) an occurrence in the preprocessing array. This motivates
the role of the hidden state: it encapsulates all preprocessing information that is
unavailable to the online algorithm but necessary for continuing the chain from
\(y\).

Thus we let the scheme and the advice \(\tau\) define an ordered
list of states to be tested by the online algorithm on challenge \(y\). We call
these the \emph{relevant states} for \(y\), and denote the list by
\(R_\tau(y)\).

Under the online-phase assumptions specified in
Section~\ref{sec:time-lowerbound}, the online algorithm tests the states in
\(R_\tau(y)\) sequentially. For each candidate state \(s'\), it evolves the path
from \((y,s')\) as if \(s'\) were the state appearing with \(y\) in the array,
and checks whether the resulting path reaches a stored endpoint. This process
ends either when the algorithm finds a preimage of \(y\), or after it exhausts
all states in \(R_\tau(y)\).

\section{Generalizations and Proof Overview}
\label{sec:generalizations-overview}

\subsection{Model Generalizations}
As a preparatory step to the generalizations, the schemes are allowed to use the auxiliary memory \(\mathcal{M}_{\mathrm{aux}}\). Although BBS note that their bounds extend to such schemes (up to constant factors; see their Appendix~A), we incorporate this explicitly into our model. The main generalization of the framework is captured by the following:
\begin{itemize}
    \item \textbf{State-adaptive schemes.}
In our model, the hidden state is chosen \emph{after} observing the oracle response. Concretely, when transitioning from $(y_{i-1},s_{i-1})$ to $(y_i,s_i)$, the next state $s_{i}$ may depend not only on the previous pair $(y_{i-1},s_{i-1})$ and the advice, but also on the newly observed output $y_{i}$ (see Figure~\ref{fig:new-model vs old-model}, right). This strictly generalizes the original BBS framework, in which the state must be fixed \emph{before} the oracle response is revealed, and hence cannot depend on $y_{i}$ (Figure~\ref{fig:new-model vs old-model}, left). 

This extra adaptivity is important because hidden states are the main tool
chain-based schemes have for avoiding collisions. If the state must be chosen
before the new output is seen, then the scheme cannot react to the particular
output that was just produced. In contrast, after observing \(y_i\), a
state-adaptive scheme can choose the next state in a way that avoids known or
likely collisions involving that output.

\item \textbf{Image-dependent online search and early termination.}
For each challenge image \(y\), the scheme and the advice specify an ordered list
\(R_\tau(y)\) of states relevant to the online search.  The online algorithm
searches only this image-dependent list, and may terminate without performing
an exhaustive search over the global state space \([S]\) (which is required in BBS when $y$ is not covered). Thus the online cost
is governed by the states actually tested for the particular challenge \(y\),
rather than by the size of the full state space.
\end{itemize}

As discussed further in Appendix~\ref{appendix:bbs-heavy-output}, these additional features are crucial ingredients in Fiat--Naor-type schemes.

\subsection{Techniques and Proof Overview}
Our analysis follows the general structure of the BBS proof. BBS give an upper bound on the
total coverage of the preprocessing chains, namely the number of distinct images
that appear along the chains, and then convert this into a lower bound on the
number of states needed to cover a constant fraction of the outputs. In our setting, the online algorithm tests only the relevant states for the
given challenge. We therefore give an upper bound on the \emph{relevant} coverage: the number of
distinct images that appear together with one of their relevant states.

As in BBS, large coverage is ruled out by showing that sufficiently many
collisions must occur among the chains, but in our setting only collisions
inside the relevant set of image-state pairs are counted. 

The collision analysis is where our proof diverges from BBS. The reason is the
state adaptivity introduced in the previous section: conditioning on the resulting state \(s_i\) at step \(i\) can bias
the distribution of \(y_i\), so \(y_i\) need not remain uniform or independent of
the past, unlike in the BBS setting. This breaks the independence structure used
in the BBS collision argument.

To handle this, in Section~\ref{subsec:relaxed process} we introduce a relaxed collision process. This reduces the problem to a balls-and-bins setting closely related to the one analyzed by Alon, Gurel-Gurevich, and Lubetzky~\cite{AGL} (henceforth AGL). In their setting, $n$ balls are allocated sequentially to $n$ bins, and AGL prove a lower bound on
the number of pairwise collisions, namely pairs of balls that are placed in the
same bin. Although their setting is very close to ours, several modifications are needed in order to match our process. These changes are mostly technical, and the overall structure of the AGL proof remains the same; we therefore defer the details to the appendix. This yields the desired coverage theorem in Section~\ref{sec:relevant-coverage-upperbound}.

In Section~\ref{sec:time-lowerbound}, we use the relevant coverage upper bound,
together with the online-phase assumptions, to obtain the online-time lower
bound. For each challenge image \(y\), we look at a prefix of the states tested by the
online algorithm and use this prefix as the selected relevant set in the relevant-coverage
theorem. The coverage theorem then implies that such short prefixes cannot account
for many challenge images in the preprocessing chains. Therefore, if the algorithm
successfully inverts many images, many of them must require testing beyond such
a short prefix.

Under the online-phase assumptions, this lower bound on the number of tested
states is converted into a lower bound on the average online time.

\section{The Fiat-Naor Algorithm in the Generalized Model}\label{sec:Fiat-Naor in the generalized model}

As discussed in Section~\ref{sec:main-result}, the main purpose of our generalized model is to capture a broader class of inversion schemes, and in particular the Fiat-Naor construction. In this section, we explain how both FN1 and FN2 (Section~\ref{sec:Fiat-Naor}) can be represented within our framework. As throughout, we suppress logarithmic factors in the storage of starting points and endpoints and in the auxiliary advice. 

\paragraph{FN1 in our model.}
Let \(S_0\) denote the number of functions
\(g_1,\ldots,g_{S_0}\), each an independent random function from \([N]\) to
\([N]\). In FN1, the hidden state is simply the function index, so the total
number of hidden states is \(S=S_0\).

The \(M\) starting points are partitioned into \(S_0\) clusters, one for each
auxiliary function \(g_s\). In the cluster indexed by \(s\in[S_0]\), each
starting point is a pair \((y_0,s)\), where \(y_0\) is chosen uniformly from
\([N]\). The state \(s\) is then kept fixed throughout the chain, as illustrated
in Figure~\ref{fig:Hellman scheme}. Thus the next
query is \(x_i=g_s(y_{i-1})\), the next output is \(y_i=f(x_i)\), and the state
update leaves \(s\) unchanged. Equivalently, the induced transition on output-state
pairs is
\[
    h(y_{i-1},s)=(f(g_s(y_{i-1})),s).
\]
The online algorithm tests the states \(s\in[S_0]\) in some fixed order, and for
each tested state follows the transition \(h\) for the chain length, roughly
\(N/M\) steps.

\paragraph{FN2 in our model.}
To represent FN2, we must also model its bypass mechanism for outputs with large
preimage sets. As before, let \(S_0\) denote the number of base functions, but
now each function is extended to take a second argument:
\(g_\sigma:[N]\times[N]\to[N]\), for \(\sigma\in[S_0]\). For notational
convenience, whenever we write \(g_\sigma(\cdot)\) with a single argument, we
mean \(g_\sigma(\cdot,0)\).

Let \(\mathcal{M}_{\mathrm{aux}}\) contain the \(M\) outputs with largest
preimage sets, together with one stored preimage for each such output. We call
the outputs in \(\mathcal{M}_{\mathrm{aux}}\) heavy, and all other outputs
light. The state-adaptivity of our model allows the scheme to react differently
after observing whether the current output is heavy or light.

The implementation is as follows. Fix a chain. Its hidden state always carries the function index \(\sigma\in[S_0]\): it is either the ordinary state \(\sigma\), or a
bypass state of the form \((\sigma,x,j)\).  Here \(x\) denotes the first query whose image was heavy in the current bypass attempt, and \(j\) is the retry counter.

The next query $x_i$ is determined from the previous pair \((y_{i-1},s_{i-1})\) as follows:
\begin{itemize}
    \item If \(s_{i-1}=\sigma\) is ordinary, set \(x_i=g_\sigma(y_{i-1})\).
    \item If \(s_{i-1}=(\sigma,x,j)\) is in bypass mode, set \(x_i=g_\sigma(x,j)\).
\end{itemize}

After observing \(y_i=f(x_i)\), the new state is chosen as follows:
\begin{itemize}
    \item If \(y_i\notin\mathcal{M}_{\mathrm{aux}}\) is light, return to the
    ordinary state: set \(s_i=\sigma\).

    \item If \(y_i\in\mathcal{M}_{\mathrm{aux}}\) is heavy, enter or continue
    bypass mode: if \(s_{i-1}=\sigma\), set \(s_i=(\sigma,x_i,1)\); if \(s_{i-1}=(\sigma,x,j)\), keep the same original query \(x\) and set
\(s_i=(\sigma,x,j+1)\).
\end{itemize}

Thus the hidden state remembers the first query that led to a heavy
output. Consequently, two different queries that hit the same heavy output
need not merge, because they produce different output-state pairs
\((y_i,(\sigma,x,1))\).

This construction has two important properties. First, every light output is
associated only with ordinary states, and hence with at most \(S_0\) possible
states. Second, when a heavy output is encountered, the state is augmented with
bypass information. Thus, if two distinct queries \(x_1\neq x_2\) both lead to
the same heavy output \(y\), the resulting output-state pairs are still
different, because the query that produced the heavy output is included in the
bypass state.

During the online phase, if the challenge \(y\in\mathcal{M}_{\mathrm{aux}}\),
the algorithm simply returns the preimage stored in the advice. Otherwise,
\(y\) is light, and we use the image-dependent online search generalization:
since light outputs appear only with ordinary states, the relevant state set has
size \(|R_\tau(y)|=S_0\). Thus the algorithm searches only over the ordinary
states.

Thus, although the scheme allocates many additional states to heavy outputs
during preprocessing, these states do not need to be searched online: heavy
outputs are handled directly using the advice, while light outputs are treated
as in the setting with no heavy outputs.

\section{Time Complexity Lower Bound -- The Online Phase}
\label{sec:time-lowerbound}

\subsection{Online Assumptions and Definitions}

In the lower-bound analysis, we assume that \(f\colon [N]\to[N]\) is sampled uniformly at random.

The online algorithm receives oracle access to \(f\), the advice
$\tau=(\mathcal M_{\mathrm{aux}},SP,EP),$
consisting of the auxiliary memory, the starting points, and the endpoints, and a challenge value \(y=f(x)\) for a uniformly chosen \(x\in[N]\).

The algorithm is first allowed a direct-inversion stage: it may make \(O(1)\) oracle queries and use the advice arbitrarily in an attempt to invert the challenge \(y\). If this stage does not find a preimage of \(y\), the algorithm proceeds to the chain-based search defined below.

By Yao's time-space tradeoff (see Section~\ref{sec:introduction}), any algorithm using only \(O(1)\) oracle queries and \(M\) bits of advice can successfully invert at most \(\widetilde O(M)\) images. Since \(M=N^\alpha\) for some \(0<\alpha<1\), this is \(o(N)\). Hence all but a negligible fraction of the successful inversions, must still be handled by the chain-based search.

We focus on schemes whose chain-based search successfully inverts at least
\(cN\) distinct challenge images, for some absolute constant \(c>0\).
This is the coverage/success notion used in the rest of the argument.

Once the scheme and the advice \(\tau\) are fixed, the chain-based online
search assigns to each challenge value \(y\in[N]\) the relevant states
\[
    R_\tau(y)=(s_1(y),s_2(y),\ldots,s_{r(y)}(y)).
\]
On input \(y\), the online algorithm tests
these states in this order.

We will also need an order on the preprocessing array itself. Since the array is
determined by the advice, we order it canonically: chains are ordered as they appear in the advice, and positions within each chain are ordered from the starting point toward the endpoint.

Before stating the assumptions, we first remove a minor ambiguity about repeated
pairs in the array. Non-unique occurrences of a pair \((y,s)\) arise only from
collisions. Since each such collision either merges two chains or creates a
self-loop, there are at most \(M=o(N)\) such exceptional occurrences. We give
the images appearing in such repeated pairs to the algorithm for free, and
absorb the loss in the slack from \(cN\) to \(cN/2\). Thus, for the analysis
below, the occurrence of each pair \((y,s)\) considered in the assumptions is unique.

For a unique occurrence of a pair \((y,s)\) in the array, let \(x\) be the
oracle query that generated this occurrence, so that \(f(x)=y\). We call this
occurrence \emph{fresh} if \(x\) was not queried earlier in the canonical order, and
\emph{non-fresh} otherwise.

\paragraph{Online-phase assumptions.}
On input \(y\), the online algorithm tests the states in \(R_\tau(y)\) sequentially, according to their order in \(R_\tau(y)\). For each tested state $ s\in R_\tau(y)$,  it starts from the pair $(y,s)$ and applies the same transition function \(h\) used in preprocessing for a prescribed number of steps, fixed once \(\tau,y\), and \(s\) are fixed. We call this the \emph{test time} of $(y,s)$ and denote by $t(y,s)$.

We require that at least \(cN/2\) of the images inverted by the chain-based
search satisfy the two assumptions below. For each such image \(y\), let \(s^\ast=s^\ast(y)\) be the first state with
which the online algorithm succeeds on finding a preimage for $y$.

\begin{itemize}
   \item \textbf{Reachability assumption.}
The pair \((y,s^\ast)\) appears in the preprocessing array, and the successful
test of \(s^\ast\) reaches the stored endpoint of the chain containing this
pair.

This assumption implies that if this occurrence lies \(d\) transition steps from
its stored endpoint, the algorithm must apply the transition function at least $d$ times to reach it. Therefore its test time is at least \(d\):
\[
    t(y,s^\ast)\ge d.
\]

\item \textbf{Freshness assumption.}
The occurrence of \((y,s^\ast)\) in the array is fresh.
\end{itemize}

\paragraph{Comparison with the BBS online assumption.}
The BBS online lower bound proceeds by considering a worst-case challenge \(y\) that is either not covered by the array or not in the image of \(f\). Using their lower bound on the number of states appearing in the array, they then assume that, on such an input, the online algorithm must search through all hidden states.

Our setting differs in two ways. First, the challenge \(y\) is generated by
choosing \(x\in[N]\) uniformly and setting \(y=f(x)\), so \(y\) always has a
preimage; in particular, the array may cover all relevant challenge images.
Second, our model allows early termination: even if an image is not covered, the inversion problem itself does not force the algorithm to exhaust all hidden states before terminating. Correspondingly, our cost \(t(y,s)\) is the actual cost of testing state \(s\)
on input \(y\), rather than the BBS cost \(t_s\), which is assigned globally to
state \(s\) as the maximum distance from any occurrence with state \(s\) to its
endpoint.

However allowing early termination comes at a cost: now a state lower bound alone no longer implies an online-time lower bound. Many states may be necessary for constructing the array, but irrelevant to the actual online search.  Therefore, we require below that successful online witnesses come from fresh occurrences.

\paragraph{\large The role of the freshness assumption.}
Freshness is central to the proof of the relevant-coverage theorem, Theorem~\ref{theorem:relevant-state-coverage}, which is used to give a lower bound on the number of states the online algorithm must test on a constant fraction of images. In that proof, the chains are exposed step by step, in canonical order, using the transition function \(h\) (recall Figure~\ref{fig:new-model vs old-model}, right). At a fresh step \(i\), where \(x_i\) has not been queried before, the value \(y_i=f(x_i)\) is uniform over \([N]\) and independent of the previous history. At a non-fresh step this independence is lost, since \(f(x_i)\) is already determined. Such non-fresh steps may create additional pairs \((y,s)\) in the array, but they do not contribute new randomness, and our collision argument, which is pivotal in the proof of the relevant-coverage theorem, does not control them. Thus, the coverage theorem controls only the part of the array generated by fresh randomness; it gives no probabilistic bound on how non-fresh repetitions may be arranged or used by the online algorithm.

This matters when passing from preprocessing to online time. Without requiring the successful pair to be fresh, the relevant-coverage bound would not rule out a scheme that uses many states on fresh steps, but then repeats many images through non-fresh steps using only a small subset of states. The online algorithm could then terminate after searching only this subset.

The same issue is hidden in BBS: their analogue of Theorem~\ref{theorem:relevant-state-coverage} is also proved only from fresh steps. They can leave this implicit because their online model has no early termination, and their time lower-bound argument considers a hard challenge that does not appear in the array. On such a hard challenge, the online algorithm is charged for searching all states appearing in the array; hence it suffices to lower bound the number of states used on fresh steps.

\subsection{Relevant Coverage Theorem}
The theorem below, proved in
Section~\ref{sec:relevant-coverage-upperbound}, gives an upper bound on the number of images that can appear
freshly in the array together with a state from a selected image-dependent set
of states. This is central to the online-time argument: if many images could be
inverted after testing only a small set of states, then many corresponding
image-state pairs would have to appear in the preprocessing array.

For each advice string \(\tau\) and image \(y\in[N]\), let
\[
    \mathcal R_\tau(y)\subseteq [S]
\]
be a set of states selected for \(y\). The selector \(\mathcal R\) is arbitrary,
but is fixed once the advice \(\tau\) is fixed. In the online-time argument,
\(\mathcal R_\tau(y)\) will be chosen from the states tested by the online
algorithm on input \(y\).

For a parameter \(S'\), define
\[
\mathrm{Coverage}_{\mathcal R}(\tau,S')
:=
\left|
\left\{
y\in[N]:
|\mathcal R_\tau(y)|\le S',
\quad
\exists\text{ fresh occurrence }(y,s)
\text{ with }s\in \mathcal R_\tau(y)
\right\}
\right|.
\]

\begin{theorem}[Relevant-state coverage]
\label{theorem:relevant-state-coverage}
Let \(M=N^\alpha\) for some \(0<\alpha<1\). Fix \(S'\) and define
\[
    A(S'):=80\sqrt{NS'M}.
\]
For every fixed scheme \((U_1,U_2)\), every fixed deterministic relevant-state
selection rule \(\mathcal R\), with overwhelming
probability over the choice of \(f\), the following holds for every advice
string \(\tau\):
\[
    \mathrm{Coverage}_{\mathcal R}(\tau,S')<A(S').
\]
\end{theorem}
The proof is given in Section~\ref{sec:relevant-coverage-upperbound}.

A straightforward conclusion from the theorem is that in order to have meaningful coverage, i.e.\ of $\Omega(N)$ images, $A(S')$ must be $\Omega(N)$, thus the number of relevant states $S'$ should be $\Omega(N/M)$.

\subsection{From Relevant Coverage to Online Time Lower Bound}

The conclusion above gives only a lower bound on the number of relevant states that must be tested for a meaningful inversion probability. This alone does not imply a time lower bound, because these states may all have a very short test time. We therefore need to show that many tested states are long, namely that they satisfy \(t(y,s)\ge \ell\) for an appropriate distance threshold \(\ell\).

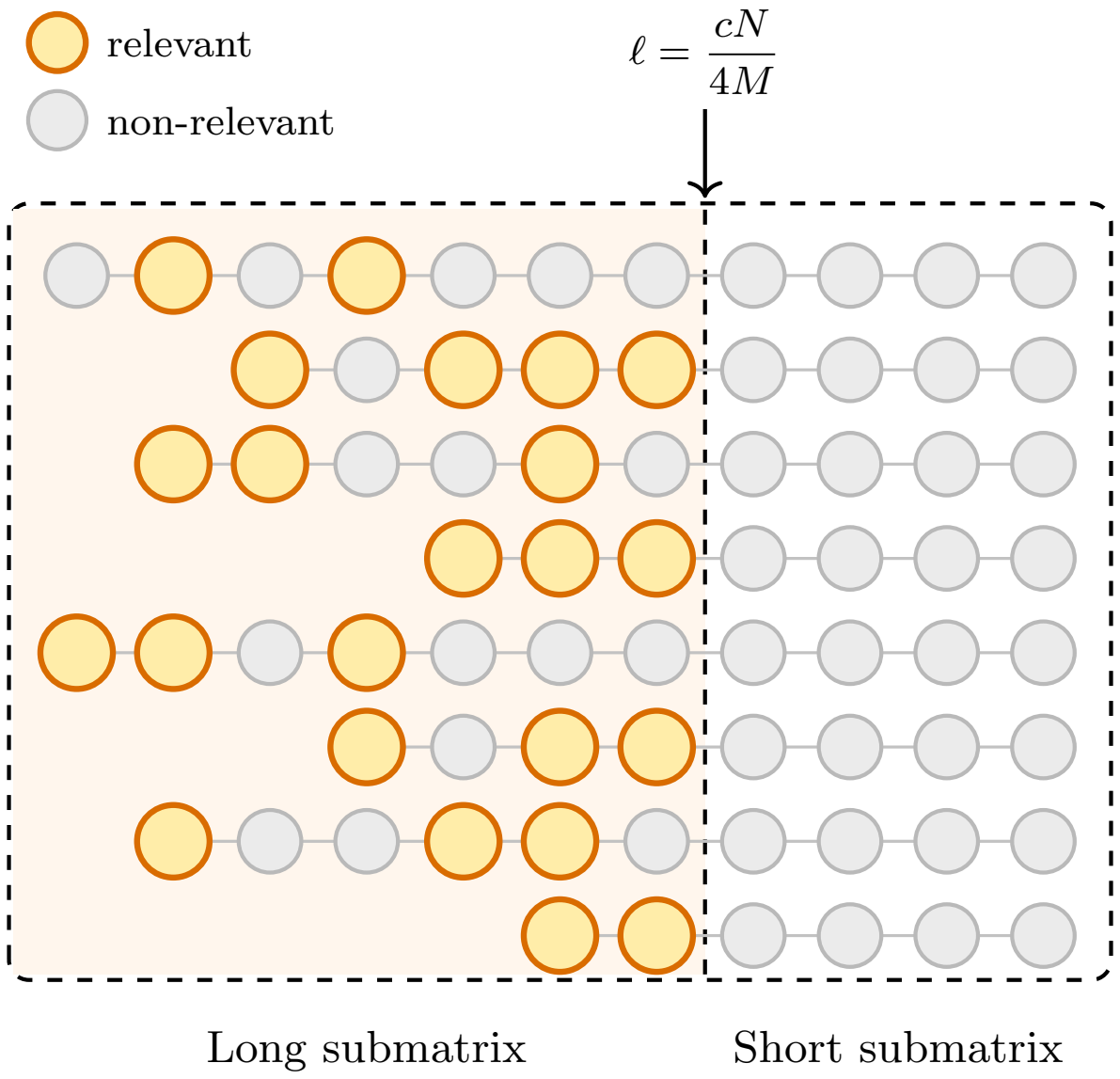
\begin{figure}[ht]
  \centering
  \begin{tikzpicture}[x=0.68cm,y=0.78cm, scale=1.0, transform shape, every node/.style={font=\small}]
    \def\C{11}               
    \def\splitcol{7}         

    \path[use as bounding box] (0,0) rectangle (\C+1.2,10.2);

    \tikzset{
      link/.style={circle, draw=gray!55, thick, minimum size=4.4mm, inner sep=0pt, fill=gray!16},
      counted/.style={circle, draw=orange!85!black, very thick, minimum size=5.1mm, inner sep=0pt, fill=yellow!75!orange!40},
      edge/.style={semithick, gray!48},
      box/.style={rounded corners, thick, dashed},
      split/.style={thick, dashed},
    }

    \draw[box] (0.3,0.75) rectangle (\C+0.7,7.75);

    \fill[orange!7] (0.35,0.80) rectangle (\splitcol+0.5,7.70);

    \draw[split] (\splitcol+0.5,0.80) -- (\splitcol+0.5,7.70);

    \pgfmathsetmacro{\xLeftLabel}{\splitcol/2+0.5}
    \pgfmathsetmacro{\xRightLabel}{(\splitcol+\C)/2+0.5}
    \node[anchor=north] at (\xLeftLabel,0.45) {Long submatrix};
    \node[anchor=north] at (\xRightLabel,0.45) {Short submatrix};

    \draw[->, thick] (\splitcol+0.5,8.6) -- (\splitcol+0.5,7.8);
    \node[anchor=south, font=\footnotesize, fill=white, inner sep=1pt]
      at (\splitcol+0.5,8.68) {$\ell=\dfrac{cN}{4M}$};

    \newcommand{\chainrow}[2]{%
      \pgfmathtruncatemacro{\startcol}{#1}
      \pgfmathsetmacro{\yy}{#2}
      \pgfmathtruncatemacro{\lastedge}{\C-1}
      \foreach \x [evaluate=\x as \next using int(\x+1)] in {\startcol,...,\lastedge}{
        \draw[edge] (\x,\yy) -- (\next,\yy);
      }
      \foreach \x in {\startcol,...,\C}{
        \node[link] at (\x,\yy) {};
      }
    }

    \chainrow{1}{7.10}
    \chainrow{3}{6.25}
    \chainrow{2}{5.40}
    \chainrow{5}{4.55}
    \chainrow{1}{3.70}
    \chainrow{4}{2.85}
    \chainrow{2}{2.00}
    \chainrow{6}{1.15}

    \foreach \x/\y in {2/7.10,4/7.10,
                       3/6.25,5/6.25,6/6.25,7/6.25,
                       2/5.40,3/5.40,6/5.40,
                       5/4.55,6/4.55,7/4.55,
                       1/3.70,2/3.70,4/3.70,
                       4/2.85,6/2.85,7/2.85,
                       2/2.00,5/2.00,6/2.00,
                       6/1.15,7/1.15}{
      \node[counted] at (\x,\y) {};
    }

    \node[counted, minimum size=4mm] at (0.8,9.2) {};
    \node[anchor=west, font=\footnotesize, fill=white, inner sep=1pt] at (1.25,9.2) {relevant};
    \node[link, minimum size=4.1mm] at (0.8,8.5) {};
    \node[anchor=west, font=\footnotesize, fill=white, inner sep=1pt] at (1.25,8.5) {non-relevant};

  \end{tikzpicture}
 \caption{The array is split at distance \(\ell=cN/(4M)\) from the endpoints
into a long and a short sub-array. The highlighted nodes are the fresh pairs
\((y,s)\) in the long sub-array with \(s\in R_\tau^{\ell,S'}(y)\), namely, one of the first \(S'\) long states tested on input \(y\).} \label{fig:long-and-short-subarrays}
\end{figure}

At a high level, the idea is as follows. Following the BBS online argument,
we split the array into short and long sub-arrays; see
Figure~\ref{fig:long-and-short-subarrays}. Since the short sub-array
contains only a limited number of entries, for many images the successful
pair must lie in the long sub-array. By the reachability assumption,
the corresponding successful test is therefore long.
It remains to show that many long states must be tested before reaching
the successful one. To this end, for each image \(y\), we consider the
first \(S'\) long states in the online search order, for a suitable choice
of \(S'\). Applying Theorem~\ref{theorem:relevant-state-coverage} with
this short list of states as the relevant states for each
image \(y\) shows that only a small fraction of images can
have their successful fresh pair among these states.
Consequently, for many images, the algorithm must test at
least \(S'\) long states before succeeding, yielding the
desired online-time lower bound.

Align all chains so that their endpoints lie in the rightmost column, and count
columns by distance from the endpoint. Let
\[
    \ell=\frac{cN}{4M},
\]
ignoring rounding issues, which only affect constants. The short subarray consists of the first \(\ell\) columns from the right, namely
the occurrences at distance \(<\ell\) from an endpoint. The long subarray
consists of all the columns to the left of column $\ell$. See Figure~\ref{fig:long-and-short-subarrays}.

Recall that we consider algorithms that successfully invert at least \(cN\)
images. By the online-phase assumptions, at least \(cN/2\) images are successfully inverted in a way that satisfies the online assumptions.

The short sub-array contains
\[
    \ell M=\frac{cN}{4}
\]
entries, and therefore contains at most \(cN/4\) distinct images. It follows
that for at least \(cN/4\) images satisfying the online assumptions, the
successful pair \((y,s^\ast)\) appears in the long sub-array.

For each such image, the pair \((y,s^\ast)\) is at distance at least \(\ell\)
from its stored endpoint. Therefore, by the reachability assumption,
\[
    t(y,s^\ast)\ge \ell .
\]

For each image \(y\), let \(R_\tau^\ell(y)\) be the ordered sublist of
\(R_\tau(y)\) consisting of states with test time at least \(\ell\):
\[
    R_\tau^\ell(y)
    :=
    \{s\in R_\tau(y): t(y,s)\ge \ell\},
\]
where the order is inherited from \(R_\tau(y)\). We call these the
\emph{long relevant states} for \(y\).
In particular, for the \(cN/4\) images identified above,
the successful state \(s^\ast\) belongs to \(R_\tau^\ell(y)\).

Set
\[
    S'=\left(\frac{c}{640}\right)^2\frac{N}{M},
\]
and let
\[
    R_{\tau}^{\ell,S'}(y)
\]
denote the prefix of \(R_\tau^\ell(y)\) of length \(S'\), or all of
\(R_\tau^\ell(y)\) if \(|R_\tau^\ell(y)|<S'\). The fresh pairs \((y,s)\) that lie in the long sub-array with \(s\in R_{\tau}^{\ell,S'}(y)\) are highlighted in Figure~\ref{fig:long-and-short-subarrays}.

Since \(|R_{\tau}^{\ell,S'}(y)|\le S'\) for every \(y\), we apply
Theorem~\ref{theorem:relevant-state-coverage} using the
relevant-state selector
\[
    \mathcal R_\tau(y):=R_{\tau}^{\ell,S'}(y).
\]
Hence, with overwhelming probability over the random choice of \(f\), fewer
than
\[
    A(S')=80\sqrt{NS'M}=\frac{cN}{8}
\]
images \(y\) have a fresh pair \((y,s)\) with
\(s\in R_{\tau}^{\ell,S'}(y)\).

We have already identified at least \(cN/4\) images whose successful pair
\((y,s^\ast(y))\) is fresh and lies in the long sub-array. Using the bound
above, fewer than \(cN/8\) of these images can have their successful state
among the first \(S'\) long relevant states, namely inside
\(R_{\tau}^{\ell,S'}(y)\). Hence, for at least \(cN/8\) images,
the successful state appears only after the first \(S'\) long relevant states.
For each such image, before succeeding, the online algorithm tests at least
\(S'\) states \(s\) with \(t(y,s)\ge \ell\).

Let $T(y)$ be the online time spent on image $y$.
Therefore, for at least \(cN/8\) challenge images \(y\), we have
\[
    T(y) \ge S'\ell .
\]
With
\[
    S'=\left(\frac{c}{640}\right)^2\frac{N}{M}
    \qquad\text{and}\qquad
    \ell=\frac{cN}{4M},
\]
this gives
\[
    T(y)
    \ge
    \left(\frac{c}{640}\right)^2\frac{N}{M}\cdot \frac{cN}{4M}
    =
    \frac{c^3}{4\cdot 640^2}\frac{N^2}{M^2} = \Omega\!\left(\frac{N^2}{M^2}\right).
\]
Since each such image has at least one preimage, averaging over a uniform
\(x\in[N]\) and using \(T\ge 0\) together with the fact that the bound above
holds for at least a \(c/8\) fraction of \(x\in[N]\),
\[
\mathbb{E}_x[T(f(x))]
\;\ge\; \frac{c}{8}\cdot \frac{c^3}{4\cdot 640^2}\cdot \frac{N^2}{M^2}
\;=\; \Omega\!\left(\frac{N^2}{M^2}\right). \qedhere
\]

\section{Upper Bound on the Relevant Coverage}\label{sec:relevant-coverage-upperbound}

In this section we prove the relevant-coverage theorem used in the online-time argument. It says that, after fixing the scheme, the advice, and the relevant-state selection rule, the preprocessing array cannot freshly cover too many images using only a small relevant state-set.

\begin{proof}[Proof of Theorem~\ref{theorem:relevant-state-coverage}]

Fix \(S'\), a scheme, and a deterministic relevant-state selection rule. We
now fix an advice string
\[
    \tau=(\mathcal M_{\mathrm{aux}},SP,EP).
\]
We first prove the theorem's bound for this fixed \(\tau\), and then take a union bound over all possible advice strings.

Together with \(f\), the advice \(\tau\) determines the preprocessing array,
which consists of at most \(M\) chains.

Given the advice \(\tau\) and an image \(y\in[N]\), the relevant-state rule
outputs a set
\[
    \mathcal R_\tau(y)\subseteq [S].
\]
The rule is fixed before $f$ is sampled, although the set $\mathcal{R}_\tau (y)$ may depend on $\tau$.

Define the set of relevant image-state pairs to be
\[
B
:=
\{(y,s) : y\in[N],\ s\in \mathcal{R}_\tau(y),\ |\mathcal{R}_\tau(y)|\le S'\}.
\]
We abbreviate \(A(S')\) as \(A\) and ignore integer-rounding issues throughout;
equivalently, one may replace \(A\) by \(\lfloor A \rfloor\). Let \(SP\) and \(EP\) be the sets of starting points and endpoints specified by \(\tau\). To analyze the relevant coverage, we consider the canonical execution of the chains induced by \(\tau\), formalized in Algorithm~\ref{alg:canonical-exec}. The procedure takes \(\tau\) and \(f\) as input and develops the chains one after another, in the order in which their starting points appear in \(SP\), with each \(sp\in SP\) paired to its matching endpoint in \(EP\). This induced ordering on the chains determines a global sequence of events $\big(\overset{x_i}{\rightarrow}(y_i, s_i)\big)_{i \ge 1}$, where the index \(i\) runs over all generated chain steps and does not reset between chains.

We restrict attention to fresh steps, namely steps \(i\) for which the oracle input \(x_i\) has not appeared earlier (see Definition~\ref{def:fresh}). If the relevant coverage is at least \(A\), then some prefix of the canonical execution contains \(A\) fresh steps whose produced pairs lie in \(B\). As we will see later, this can happen only if this prefix contains fewer than \(M\) collisions: once every chain has collided, no chain can continue to generate new covered images.

Thus, it remains to bound the probability that the fresh steps produce \(A\) pairs in \(B\) while creating fewer than \(M\) counted collisions.

We prove this bound by switching to a relaxed collision process, closely related to the balls-and-bins model of Alon, Gurel-Gurevich, and Lubetzky (AGL). An adapted form of their collision theorem then gives the required probability bound. Finally, we take a union bound over all advice strings.

\begin{algorithm}
\caption{Canonical execution of $\tau$}\label{alg:canonical-exec}
\KwIn{$f$, $\tau=(\mathcal{M}_{\mathrm{aux}}, SP, EP)$.}
$\mathrm{Seen}_X \gets \emptyset$,\quad $BHits=0$,\quad $t \gets 0$,\quad $i \gets 0$\;
\ForEach{$sp \in SP$ with matching endpoint $ep \in EP$}{
    $i \gets i+1$\;
    generate the event $\overset{x_i}{\rightarrow}(y_i, s_i)$ by applying $h$ to $sp$\;
    \While{$(y_i, s_i) \neq ep$}{
        \If{$x_i \notin \mathrm{Seen}_X$}{
            $\mathrm{Seen}_X \gets \mathrm{Seen}_X \cup \{x_i\}$\;
            
            \If{$(y_i,s_i)\in B$}
            {
            $BHits \gets BHits +1$
            }
            $t \gets t+1$\;\label{line:t-incremented}
        }
        $i \gets i+1$\;
        generate the next event via $h(y_{i-1}, s_{i-1}, \mathcal{M}_{\mathrm{aux}}) = (y_i, s_i)$\;
    }
}
\end{algorithm}

\begin{definition}[Fresh step]\label{def:fresh}
A step $i$ is \emph{fresh} if the query $x_i$ has not appeared at any previous step, i.e., $x_i \notin \mathrm{Seen}_X$. The counter $t$ (line~\ref{line:t-incremented}) records the number of fresh steps.
\end{definition}

This definition is central to the proof. Since \(f\) is a random function, whenever
\(x_i\) has not been queried before, the value $y_i=f(x_i)$ is uniform over \([N]\) and independent of the previous history.

\begin{definition}[\(\mathrm{Col}_1(t)\)]
\label{def:col1}
Among the first \(t\) fresh steps, \(\mathrm{Col}_1(t)\) counts the number of
collisions involving relevant pairs: namely, steps that generate a pair
\((y,s)\in B\) that has already appeared in an earlier fresh step.
\end{definition}

We interpret the next lemma through the following counting process. The chains
are exposed as in Algorithm~\ref{alg:canonical-exec}, producing fresh steps one
after another. The counter \(\mathrm{BHits}\) counts fresh steps whose generated
pair lies in \(B\), while \(\mathrm{Col}_1\) counts only those such steps that
collide with an earlier fresh step. Fresh steps outside \(B\) are still part of
the execution, but contribute to neither counter.

The point of the lemma is that if the chains cover more than \(A\) relevant outputs, then the process must reach \(A\) fresh hits in \(B\) before \(M\) collisions in $B$ have occurred.

\begin{lemma}\label{lemma:coverage-to-collisions}
\[
\Pr[\mathrm{Coverage}_{\mathcal R}(\tau, S') > A] \;\le\; \Pr\bigl[\exists t\le N :
\mathrm{BHits}(t)= A \ \text{and} \ \mathrm{Col}_1(t) < M\bigr].
\]
Here \(\mathrm{BHits}(t)\) is the value of the counter \(\mathrm{BHits}\) in Algorithm~\ref{alg:canonical-exec}
after the first \(t\) fresh steps of its execution.
\end{lemma}

\begin{proof}
Assume that \(\mathrm{Coverage}_{\mathcal R}(\tau,S')>A\). By definition, each covered output contributes one fresh hit in \(B\), hence \(\mathrm{BHits}\) must eventually exceed \(A\). We fix $t\le N$ (there can be at most $N$ fresh steps) to be the first fresh step at which \(\mathrm{BHits}(t)=A\).

We claim that \(\mathrm{Col}_1(t)<M\). Observe that every collision stops at least one chain from contributing fresh steps: if two distinct chains reach the same pair \((y,s)\), then by determinism their subsequent steps coincide, so only one of them can continue to produce new queries; similarly, if a chain collides with itself, it enters a loop and produces no further new queries. Thus each collision reduces the number of active chains. Since we begin with at most \(M\) chains, after \(M\) collisions no chain can generate new queries, in particular no further fresh steps landing in \(B\), can occur.  This contradicts the fact that
\(\mathrm{BHits}\) later exceeds \(A\).

Therefore \(\mathrm{Col}_1(t)<M\), and the desired event occurs.
\end{proof}

Lemma~\ref{lemma:coverage-to-collisions} reduces the coverage bound to a collision statement: for \(\mathrm{Coverage}_{\mathcal R}(\tau,S')\) to exceed \(A\), the canonical execution must reach \(A\) fresh hits in \(B\) while accumulating fewer than \(M\) counted collisions. It remains to show that this event is very unlikely.

To prove this, we compare the fresh-step process induced by the canonical execution to a relaxed adaptive balls-and-bins process studied by Alon, Gurel-Gurevich, and Lubetzky~\cite{AGL}.

\subsection{Relaxed Process}\label{subsec:relaxed process}

\paragraph{Alon, Gurel-Gurevich, and Lubetzky~\cite{AGL}.}
AGL studied an adaptive balls-and-bins model with \(n\) bins in which balls arrive sequentially. At each step, \(k\) bins are sampled independently and uniformly, and an algorithm constrained to \(m\) bits of memory selects one of these \(k\) bins for the allocation of the incoming ball. The memory restriction means that the algorithm's choice at a given step can depend on the history only through its current memory state. The result of AGL that we use is a high-probability lower bound on the number of collisions produced by any such algorithm.

Two features of AGL's analysis are relevant for us, and we keep them separate. First, their proof is not carried out in the model just described, but in a more permissive \emph{relaxation of the model} into which our process can be embedded. Second, their bound is established in a \emph{generalized form} of the claim that allows only a designated subset of bins to be eligible for receiving balls. We describe each in turn, before stating the form of the bound we use.

\paragraph{AGL relaxation.}
In the original model, at each step \(t\), the algorithm is given \(k\) independently and uniformly sampled bins from \([n]\), and must select one of them as the location of the current ball. In the relaxed model of AGL, this is replaced by the following rule: at each step \(t\), the algorithm chooses a distribution \(Q_t\) over \([n]\) satisfying
\[
\|Q_t\|_\infty \le \frac{k}{n},
\]
and the current ball is then placed in a bin sampled from \(Q_t\).

They also relax the memory restriction. Rather than viewing the algorithm as an automaton with \(2^m\) memory states, they assume only that there is a predetermined family \(\mathcal{Q}\) of at most \(2^m\) distributions over \([n]\) each of which satisfies the above $ \ell_\infty$ constraint.
At round \(t\), after observing the entire past history, the algorithm chooses any distribution \(Q_t \in \mathcal{Q}\), and the next ball is then placed according to \(Q_t\). 
Thus, the algorithm may use the full history when deciding \emph{which} distribution to apply, but the set of available distributions is fixed in advance and has size at most \(2^m\). This is the relaxed model to which AGL's lower-bound argument applies. 

\paragraph{Generalization to eligibility sets.}
AGL also consider a generalized version of the relaxed allocation process with
an increasing sequence of eligible sets $B_1\subseteq B_2\subseteq\cdots\subseteq[n],$
where \(B_r\) is determined by the history before round \(r\). In round \(r\),
the algorithm chooses a distribution \(Q_r\), a candidate bin \(J_r\sim Q_r\) is
sampled, and a ball is placed only if \(J_r\in B_r\). If \(J_r\notin B_r\), the
round produces no ball and the bin loads remain unchanged. The collision count
is taken only over the balls that are actually placed.

Let
\[
K_t(j) \;:=\; \sum_{r=1}^{t} \mathbf{1}\{J_r=j\}\,\mathbf{1}\{j\in B_r\},
\qquad
\mathrm{Col}_2(t) \;:=\; \sum_{j=1}^{n}\binom{K_t(j)}{2},
\]
so that \(K_t(j)\) counts the balls placed in bin~\(j\) through round~\(t\),
and \(\mathrm{Col}_2(t)\) counts the pairwise collisions. In Theorem~3.4 of~\cite{AGL}, AGL establish a high-probability lower bound on \(\mathrm{Col}_2(t)\) within the relaxed model described above.

\paragraph{The adapted AGL theorem.}
We use a slightly modified form of \cite[Theorem~3.4]{AGL}. Two changes are needed for our application. First, AGL bound the pairwise collision count \(\mathrm{Col}_2\), whereas our application requires the balls-and-bins analogue
\[
\mathrm{Col}_1(t) := \sum_{j=1}^{n} \max\{K_t(j) - 1,\; 0\},
\] 
which counts the number of balls that land in bins that were already occupied. 
Second, in our application the eligible set \(B\) is fixed throughout the run, rather than an adaptive increasing sequence \(B_1\subseteq B_2\subseteq\cdots\) as in AGL. This lets us state the bound in terms of \(|B|=b\), rather than the total number of bins \(n\). 
These two changes do not affect the overall structure of the AGL proof, but they require some care at a few local points. We prove the following adapted version of \cite[Theorem~3.4]{AGL} in Appendix~\ref{app:adapted-agl}.

For a distribution \(Q\) over \([n]\) and a subset \(B\subseteq[n]\), write
\[
    Q(B):=\sum_{u\in B} Q(u).
\]

\begin{theorem}[Adapted AGL collisions bound]\label{thm:adapted-agl}
Consider the following balls-and-bins setting:
\begin{enumerate}
    \item Let $B \subseteq [n]$ be a fixed subset of the bins with $|B|=b$.
    \item The online adaptive algorithm has a pool of $2^m$ possible strategies, where each strategy $Q$ satisfies $\|Q\|_\infty \le k/b$. The algorithm selects a sequence of strategies $Q_1, \ldots, Q_t$ adapted to a filtration $(\mathcal{F}_i)$.
    \item There are $t$ rounds, where in round $j$ a new potential location for a ball is chosen according to $Q_j$. If this location belongs to $B$, a ball is positioned there (otherwise, nothing happens).
\end{enumerate}
Let $\mathcal T := \sum_{j=1}^t Q_j(B),$ and fix a threshold \(\lambda \le b\). If \(\lambda>\sqrt{1000tkm}\), then
\[
\Pr\!\left(
\mathcal T\ge \lambda,\;
\mathrm{Col}_1(t)<\frac{\lambda^2}{40b}
\right)
\le
\exp\!\left(-\frac{\lambda^2}{400b}+2\right)+\exp(-4m+2).
\]
\end{theorem}

\paragraph{Relaxing our setting to match the AGL relaxation.}

By Lemma~\ref{lemma:coverage-to-collisions}, large coverage implies that for
some fresh time \(t\le N\), the execution has \(A\) hits in \(B\) and fewer than
\(M\) counted collisions. We bound this event for each value \(t\), and then apply a union bound over \(t\le N\).

Fix \(t\le N\). We extract from the canonical execution the subsequence consisting of its first \(t\) fresh steps, and use this subsequence as the \(t\) rounds of the relaxed balls-and-bins process. For round \(r\), let \(\mathcal F_{r-1}\) be the full canonical history revealed before the corresponding fresh step in the original execution, including both fresh and non-fresh steps. Thus non-fresh steps are not rounds of the relaxed process, but they are included in the history on which the next strategy may depend.

\begin{itemize}
  \item \textbf{Bins.} Each fresh step generates a pair
  \((y,s)\in[N]\times[S]\). We identify each generated pair with a bin,
  giving bin space \([N]\times[S]\) of size \(n = NS\).
  
  \item \textbf{Eligible set.} Only pairs whose state lies in a relevant set of
  size at most \(S'\) are tracked, so we take
  \[
    B \;=\; \{(y,s) : y\in[N],\; s\in \mathcal{R}_\tau(y),\; |\mathcal{R}_\tau(y)|\le S'\},
    \quad b=|B| \;\le\; NS'.
  \]
  
  \item \textbf{Additional parameters.} We set \(k = S'\) and \(m=M\).
\end{itemize}

In summary, the parameters of the embedding are
\[
  n = NS, \qquad b \le NS', \qquad k = S', \qquad m = M.
\]

It remains to verify that the fresh-step distributions fit the two constraints
of the relaxed model: the allocation bound \(\|Q_t\|_\infty \le k/b\), and the size bound \(2^m\) on the family of distributions. We treat these as two separate parts: an \emph{allocation relaxation} and a \emph{memory relaxation} verified in turn below.

\emph{Allocation relaxation.} In the relaxed process, we give the algorithm more freedom: at step $r$ after observing the entire history, it may choose an arbitrary distribution \(Q_r\) over \([N]\times[S]\) for the generation of the next pair. The relaxation replaces the two-stage generation of \(y_r\) and then \(s_r\) by a direct sampling of the pair \((y_r,s_r)\).

We now verify the constraint \(\|Q_r\|_\infty\le k/b\). In the original
process, at the fresh step corresponding to round \(r\), the oracle answer
\(y_r\) is uniform over \([N]\) and independent of the previous history. The
algorithm may choose \(s_r\) after seeing \(y_r\), but no individual pair
\((y,s)\in[N]\times[S]\) can be generated with probability greater than
\(1/N\). With the parameter choice above,
\[
  \frac{k}{b} \;\ge\; \frac{S'}{NS'} \;=\; \frac{1}{N},
\]
so the constraint of the relaxed process is always satisfied.

\emph{Memory relaxation.}
In the original process, once the advice is fixed, the distribution of the new generated image-state pair at each fresh step is completely determined by the previous pair (recall Figure~\ref{fig:new-model vs old-model}). Since there are at most \(N\cdot S \le 2^M\) possible previous pairs (as $\log S=o(M)$), the set of realizable fresh-step distributions has size at most \(2^M\). The AGL relaxation allows the algorithm to observe the entire past history and select \(Q_t\) from any predetermined family of size at most \(2^M\); the realizable fresh-step distributions fit within this budget, so every fresh-step distribution of the original process is admissible in the relaxed process.

\subsection{Concluding the Proof of the Relevant Coverage}

By Lemma~\ref{lemma:coverage-to-collisions}, it remains to bound the probability
that for some fresh time \(t\le N\), the process has \(A\) actual hits in \(B\)
while producing fewer than \(M\) counted collisions. The adapted AGL theorem is
stated in terms of the total probability mass assigned to \(B\):
\(\mathcal T=\sum_{r=1}^t Q_r(B)\), rather than in terms of the actual number of
hits. We therefore first show that, except with very small probability,
\(\mathrm{BHits}(t)\ge A\) implies \(\mathcal T\ge A/2\)

Fix \(t\le N\) for the remainder of this section.

Let \(J_r\) be
the pair generated at the \(r\)-th fresh step, and let
\(\mathcal F_{r-1}\) denote the history of all pairs (fresh and
non-fresh) produced before the \(r\)-th fresh step. Define
\[
\mathrm{BHits}(t) \;:=\; \sum_{r=1}^t \mathbf 1\{J_r\in B\},
\qquad
\mathcal T \;:=\; \sum_{r=1}^t Q_r(B),
\]
so that \(\mathrm{BHits}(t)\) is the number of balls placed in \(B\)
during the first \(t\) rounds, and \(\mathcal T\) is the total
probability mass the algorithm assigns to~\(B\) over those rounds.

\begin{claim}\label{claim:bhits-concentration}
\[
\Pr\!\left[\mathrm{BHits}(t)\ge A,\ \mathcal T<A/2\right]\;\le\;e^{-4M}.
\]
\end{claim}

\begin{proof}
Since \(J_r\sim Q_r\) conditional on \(\mathcal F_{r-1}\),
\[
\mathbb{E}\!\left[\mathbf 1\{J_r\in B\}\mid \mathcal F_{r-1}\right]
\;=\;Q_r(B).
\]
Hence \(Z_r := \mathrm{BHits}(r) - \sum_{s=1}^r Q_s(B)\) is a martingale
with increments in \([-1,1]\) and predictable quadratic variation
bounded by~\(\mathcal T\). Applying Freedman's
inequality~\cite[Thm.~1.6]{Freedman1975} with \(a=A/2\), \(v=A/2\),
and \(R=1\) gives
\[
\Pr\!\left[\mathrm{BHits}(t)\ge A,\ \mathcal T<A/2\right]\le e^{-cA}
\]
for an absolute constant \(c>0\). Since \(A=\Theta(\sqrt{MNS'})\) and
\(M=N^\alpha\) with \(\alpha<1\), we have \(A\gg M\), so
\(e^{-cA}\le e^{-4M}\) for \(N\) sufficiently large.
\end{proof}

Hence
\[
\Pr\!\left[\mathrm{BHits}(t)= A,\ \mathrm{Col}_1(t)<M\right]
\le
\Pr\!\left[\mathcal T\ge A/2,\ \mathrm{Col}_1(t)<M\right]+e^{-4M}.
\]

By the choice of \(A\), since \(b=|B|\le NS'\),
\begin{equation}\label{eq:simplifying-the-proof}
\frac{(A/2)^2}{400\,b}
\;=\;\frac{1600\,NS'M}{400\,b}
\;\ge\;\frac{4\,NS'M}{NS'}
\;=\;4M .
\end{equation}
In particular
\((A/2)^2/(40b)\ge M\). Therefore,
\[
\Pr\!\left[\mathcal T\ge A/2,\ \mathrm{Col}_1(t)<M\right]
\le
\Pr\!\left[
\mathcal T\ge A/2,\ 
\mathrm{Col}_1(t)<\frac{(A/2)^2}{40b}
\right].
\]

Combining the two probability inequalities above gives
\[
\Pr\!\left[\mathrm{BHits}(t)= A,\ \mathrm{Col}_1(t)<M\right]
\le
\Pr\!\left[
\mathcal T\ge A/2,\ 
\mathrm{Col}_1(t)<\frac{(A/2)^2}{40b}
\right]
+e^{-4M}.
\]

The right-hand side is exactly the form to which Theorem~\ref{thm:adapted-agl} applies. We apply it to the set \(B\) of relevant image-state pairs, with parameters \(k=S'\), \(m=M\), and \(\lambda=A/2\). To invoke it we first show that its two conditions are satisfied:

The condition \(\lambda \ge \sqrt{1000tS'M}\) follows from $\lambda = A/2= 40\sqrt{NS'M}=\sqrt{1600NS'M}\ge \sqrt{1000tS'M}$ for \(t\le N\). For the condition \(A/2\le b\): \(B\) is the set of image/state pairs on which we want to bound the coverage, and the coverage can never exceed the number of images in \(B\), which is at most \(b=|B|\). Hence the case \(A>b\) is vacuous, so we may assume \(A\le b\) without loss of generality; in particular, \(A/2\le b\).

Thus, Theorem~\ref{thm:adapted-agl} yields
\[
\Pr\!\left[\mathrm{BHits}(t)=A,\ \mathrm{Col}_1(t)<M\right]
\;\le\; e^{-\tfrac{(A/2)^2}{400b}} +2e^{-4M}
\;\le\;e^{-3M},
\]

where the last step uses inequality~\eqref{eq:simplifying-the-proof}
and holds for \(N\) sufficiently large.

Finally, we take a union bound over all \(2^M\) advice strings and the
\(t\le N\) prefixes:
\begin{align*}
  \Pr\!\big[\,\exists\,\tau:\ \mathrm{Coverage}_{\mathcal R}(\tau, S') \ge A\,\big]
  &\le 2^M \cdot \Pr\!\big[\,\mathrm{Coverage}_{\mathcal R}(\tau, S') \ge A\,\big] \\
  &\le 2^M \cdot N \cdot \Pr\!\big[\,\text{BHits}(t)= A,\ \mathrm{Col}_1(t) < M\,\big] \\
  &\le 2^M \cdot N \cdot e^{-3M} \\
  &\le e^{-M}.
\end{align*}

which is sufficiently small for $M=N^{\alpha}, 0<\alpha<1$.

\end{proof}

\section{Discussion and Future Directions}\label{sec:candidate-worst-case-functions}

The most natural next step is to extend the analysis to worst-case functions,
with the goal of obtaining a lower bound matching the Fiat--Naor tradeoff
\[
    TM^3 = \widetilde{\Omega}(N^3).
\]

We conclude by describing a candidate hard distribution of functions for which
the Fiat--Naor construction appears to require the above tradeoff.

\paragraph{A candidate hard distribution.}
Assume first that the memory parameter \(M\) is fixed when the function is
chosen. We sample \(f:[N]\to[N]\) as follows. First choose uniformly a set
\(H\subseteq[N]\) of size \(|H|=2M\). Then, independently for each \(x\in[N]\),
set
\[
    f(x)=
    \begin{cases}
        \text{uniform in } [N], & \text{with probability } 1/2,\\
        \text{uniform in } H, & \text{with probability } 1/2.
    \end{cases}
\]
Thus a fresh query hits any fixed heavy output with probability
\(\Theta(1/M)\), rather than \(\Theta(1/N)\) as in the uniform case. The heavy
outputs form a small set of images, but they carry large preimage mass, and therefore create many collisions while remaining difficult to identify completely with limited memory.

The choice \(|H|=2M\) prevents the algorithm from simply storing all heavy
outputs in a lookup table. At present, no method is known for reliably
distinguishing these heavy outputs from ordinary images during the chain
construction using the allowed memory. Thus some heavy outputs may remain
undetected, and when a chain reaches one of them the algorithm does not know
whether to bypass it or treat it as an ordinary image. Current constructions
avoid the resulting collisions by increasing the number of states, and this
increase is what leads to the worse Fiat-Naor tradeoff.

When the memory bound is not fixed in advance, we can instead sample a single
function containing heavy-output sets at all relevant scales. Choose disjoint
buckets
\[
    H_0,\ldots,H_{\log N-1}\subseteq[N]
\]
uniformly at random, with
\[
    |H_i|=N^{i/\log N}
    \qquad
    (0\le i\le \log N-1).
\]
Then, independently for each \(x\in[N]\), choose an index
\(i\in\{0,\ldots,\log N-1\}\) uniformly and sample \(f(x)\) uniformly from
\(H_i\).

For every memory scale \(M\), there is a bucket \(H_i\) of size at least
\(2M\) and at most $O(M)$. Each output in this bucket is hit by a fresh query with
probability
\[
    \Theta\!\left(\frac{1}{M\log N}\right).
\]
Thus, up to logarithmic factors, this single distribution contains the same
heavy-output obstruction as the fixed-\(M\) construction at every memory scale.

\appendix
\section{An Unrealistically Strong Lower Bound in the BBS Model}\label{appendix:bbs-heavy-output}

We now show that for non-uniform function distributions, the BBS framework can imply an unrealistically strong lower bound on the online time.

Fix a distinguished output $y^*\in[N]$, and sample a function $f:[N]\to[N]$ as follows: for every input $x\in[N]$, independently, let $f(x)=y^*$ with probability $\frac12,$ and otherwise let $f(x)$ be uniform over $[N]$.

The key point is that in the BBS model the hidden state associated with a step is fixed \emph{before} the oracle answer is seen (see Figure~\ref{fig:new-model vs old-model}, left). Thus, at a fresh step $i$, the algorithm first determines the query $x_i$ together with the state $s_i$, and only then receives the value $y_i=f(x_i)$. In particular, the choice of state cannot depend on whether the outcome is the heavy output $y^*$ or some other output $y\in[N]$.

Consequently, the algorithm cannot reserve a special treatment for $y^*$. Any strategy that is meant to cope with the frequent appearance of $y^*$ must already be built into the state choice \emph{before} the outcome is known, and therefore must be applied uniformly to all possible outputs. In other words, if avoiding the many collisions caused by $y^*$ requires a large number of states, then this large state space must be assigned for every output, not only for $y^*$.

When the BBS lower-bound argument is then translated into an online-time lower bound, this inflated state requirement turns into an unrealistically large lower bound on the online time. Thus, for this non-uniform distribution, the BBS framework produces a lower bound that is artificially too strong.

Let us now see how this argument works formally.
The main claim of BBS is an upper bound of $A$ on the net coverage, where $A$ is chosen as a function of $N$, $S$, and $M$, as in our setting. Their proof introduces a counting algorithm that follows the chains as they evolve from their starting points. Their analysis reduces the task of bounding the net coverage to proving that, among the first $A$ fresh steps (steps whose query has not appeared in any previous step), the probability of seeing fewer than $M$ collisions is negligibly small. Since we are interested in schemes that cover a meaningful fraction of the output space, we may assume that $A=\Theta(N)$.

Now consider the first $A$ fresh steps. For each state $s\in[S]$, declare its first $A/(2S)$ occurrences among these fresh steps to be \emph{unsaturated}. Since there are only $S$ states, the total number of unsaturated fresh steps is at most $S\cdot \frac{A}{2S}=\frac{A}{2}.$
It follows that at least $A/2$ of the fresh steps are \emph{saturated}, meaning that at the moment they occur, their state has already appeared at least $A/(2S)$ times among earlier fresh steps.

Fix such a saturated fresh step $i$. In the BBS model, the state $s_i$ is fixed before the answer to the fresh query is revealed. Therefore, even conditioned on the entire previous history, we still have $\Pr[y_i=y^*\mid \text{history}]=1/2$. The same holds for each earlier fresh step in which the same state $s_i$ appeared, and since the step is saturated there are at least $A/(2S)$ such earlier steps.

It follows that, unconditionally, the probability that step \(i\) collides is
at least the probability that \(y_i=y^*\) and that one of those earlier outcomes
is also equal to \(y^*\). In particular, as soon as \(A/(2S)\ge 1\), this
probability is at least \(1/4\). Since there are at least \(A/2\) saturated
fresh steps and \(A=\Theta(N)\), a standard concentration argument implies that
with overwhelming probability the total number of collisions is much larger
than \(M\) for any nontrivial choice \(M\ll N\), completing the argument.

It is therefore enough to take $A=2S$ for the coverage upper bound to follow. Consequently, if one wants to cover a meaningful fraction of the output space then $A=\Theta(N)$, and hence $S=\Theta(N)$.

At this point, the online-time analysis proceeds exactly as in BBS, and therefore incurs the same multiplicative dependence on the number of states. Since here $S=\Theta(N)$, this yields an online time of order $N$ for every $M<<N$.

This is clearly far above the known upper bounds. Furthermore for this distribution, $FN2$ can even achieve $T=M=\tilde{O}(N^{2/3})$ since it can bypass this $y^\ast$ and treat the remaining of the outputs like the random function case.

\section{Adapting Theorem~3.4 from AGL}\label{app:adapted-agl}

We prove the form of the AGL collision lower bound used in
Theorem~\ref{thm:adapted-agl}.  The statement is naturally related to the
fixed-eligible-set case of \cite[Theorem~3.4]{AGL}.  We keep the bin
space \([n]\), and let \(B\subseteq[n]\) be the fixed set of tracked bins.  Since \(B\) is fixed throughout, the proof follows the simpler argument of \cite[Theorem~3.1]{AGL}, with two additional indicators and with \(b:=|B|\) replacing \(n\).

Let \(b:=|B|\) and let $J_r$ be the actual position of the ball that was allocated at step $r$.  A fixed family \(\mathcal Q\) of at most \(2^m\) distributions
on \([n]\) is given, and every \(\nu\in\mathcal Q\) satisfies
\[
\|\nu\|_\infty\le \frac{k}{b}.
\]
At round \(r\), the algorithm chooses \(Q_r\in\mathcal Q\) according to the
history, and then a bin \(J_r\sim Q_r\) is sampled.  If \(J_r\notin B\), no tracked
ball is placed in that round.  For \(i\in[n]\), define
\[
K_t(i):=\sum_{r=1}^t \mathbf 1\{J_r=i\}\mathbf 1\{i\in B\},
\]
and write the one-collision count as
\[
\mathrm{Col}_1(t)
:=
\sum_{i=1}^n \max\{K_t(i)-1,0\}
=
\sum_{r=1}^t
\mathbf 1\{J_r\in B\}\mathbf 1\{K_{r-1}(J_r)\ge 1\}.
\]
The last equality records each placed ball exactly when it lands in a bin that
was already occupied.  Finally, set
\[
\mathcal T:=\sum_{r=1}^t Q_r(B).
\]

We prove that, for every deterministic \(\lambda\le b\) satisfying
\(\lambda>\sqrt{1000tkm}\),
\[
\Pr\!\left(
\mathcal T\ge \lambda,\;
\mathrm{Col}_1(t)<\frac{\lambda^2}{40b}
\right)
\le
\exp\!\left(-\frac{\lambda^2}{400b}+2\right)+\exp(-4m+2).
\]

\begin{lemma}[AGL's Proposition~2.1]\label{lem:agl-prop-2.1}
Let \((Z_j)\) be a sequence of random variables adapted to the filtration
\((\mathcal F_j)\), with \(0\le Z_j\le M_0\), and let
\(Y_j=\mathbb E[Z_j\mid\mathcal F_{j-1}]\).  Then
\[
\Pr\!\left(
\left\{
\left|\frac{\sum_{j\le t} Z_j}{\sum_{j\le t} Y_j}-1\right|\ge \frac12
\ \text{and}\
\sum_{j\le t}Y_j\ge h
\right\}
\text{ for some }t
\right)
\le
\exp\!\left(-\frac{h}{20M_0}+2\right).
\]
\end{lemma}

\begin{proof}
This is Proposition~2.1 of~\cite{AGL}.
\end{proof}

\paragraph{Auxiliary quantities.}
For \(\nu\in\mathcal Q\), define
\[
\tilde Q_j(i):=Q_j(i)\mathbf 1\{i\in B\}\mathbf 1\{K_{j-1}(i)=0\},
\]
and
\[
x_r^\nu
:=
\nu(J_r)\mathbf 1\{J_r\in B\}\mathbf 1\{K_{r-1}(J_r)=0\},
\qquad
v_r^\nu
:=
\mathbb E[x_r^\nu\mid\mathcal F_{r-1}]
=
\sum_{i=1}^n \tilde Q_r(i)\nu(i).
\]
We also write
\[
X_j^\nu:=\sum_{r=1}^j x_r^\nu,
\qquad
V_j^\nu:=\sum_{r=1}^j v_r^\nu.
\]

This is the point at which our proof departs from AGL. The two modifications---restricting to the eligible bin set and accounting for collisions---are encoded by the two indicators above. The first, \(\mathbf 1\{J_r\in B\}\), restricts attention to rounds in which the ball lands in the fixed tracked set~\(B\). The second, the first-arrival indicator \(\mathbf 1\{K_{r-1}(J_r)=0\}\), selects a single representative ball for each occupied bin: namely, the first ball to enter that bin. This is precisely the bookkeeping required by~\(\mathrm{Col}_1\): when a new ball lands in a bin that already contains several balls, we record a single collision with that bin rather than one collision per previously deposited ball. Equivalently, to count collisions against earlier rounds it suffices to keep one representative per occupied bin, and we take this representative to be the first arrival. Consequently, the proof tracks the occupied set, represented by its first arrivals, rather than the full multiset of balls in each bin.

Consequently, for every \(\nu\in\mathcal Q\),
\[
X_{j-1}^\nu
=
\sum_{r=1}^{j-1}
\nu(J_r)\mathbf 1\{J_r\in B\}\mathbf 1\{K_{r-1}(J_r)=0\}
=
\sum_{i\in B} \nu(i)\mathbf 1\{K_{j-1}(i)\ge 1\};
\]
that is, \(X_{j-1}^\nu\) is the probability mass that \(\nu\) assigns to the bins in~\(B\)
already occupied before round~\(j\). In particular, taking \(\nu=Q_j\), the quantity \(X_{j-1}^{Q_j}\) is the conditional probability, given the history, that round~\(j\) creates a collision.

Now let
\[
Z_j:=\mathbf 1\{J_j\in B\}\mathbf 1\{K_{j-1}(J_j)\ge 1\},
\]
so that \(\mathrm{Col}_1(t)=\sum_{j=1}^t Z_j\). Specializing the
distribution  \(\nu\) to \(\nu=Q_j\) gives
\[
\mathbb{E}[Z_j\mid\mathcal F_{j-1}]
=
\Pr[J_j\in B,\ K_{j-1}(J_j)\ge 1\mid\mathcal F_{j-1}]
=
X_{j-1}^{Q_j}.
\]
Thus $\mathrm{Col}_1(t)$ is a sum of random variables $Z_j$ whose conditional expectations are
\(X_{j-1}^{Q_j}\), and
Lemma~\ref{lem:agl-prop-2.1} applies. Taking \(M_0=1\) and threshold
\(h=\lambda^2/(20b)\) yields
\[
\Pr\!\left[
\mathrm{Col}_1(t)<\frac{\lambda^2}{40b}
\ \text{and}\
\sum_{j=1}^t X_{j-1}^{Q_j}\ge \frac{\lambda^2}{20b}
\right]
\le
\exp\!\left(-\frac{\lambda^2}{400b}+2\right).
\]
Therefore the remainder of the proof is devoted to establishing a high-probability lower bound on
\(\sum_{j=1}^t X_{j-1}^{Q_j}\).

\begin{lemma}\label{lem:X-lower-bound}
Assume \(\lambda\le b\) and \(\lambda>\sqrt{1000tkm}\).  Then
\[
\Pr\!\left[
\mathcal T\ge\lambda,\
\sum_{j=1}^t X_{j-1}^{Q_j}<\frac{\lambda^2}{20b}
\right]
\le
\exp(-4m+2).
\]
\end{lemma}

\begin{proof}

As in AGL, we prove the lemma using two claims. The first claim uses
Lemma~\ref{lem:agl-prop-2.1} to show that, with high probability,
\(X_{j-1}^{\nu}\) is not much smaller than its predictable counterpart
\(V_{j-1}^{\nu}\). The second claim gives a deterministic lower bound on
\(\sum_{j=1}^t V_{j-1}^{Q_j}\). Together, these imply the desired
lower bound on \(\sum_{j=1}^t X_{j-1}^{Q_j}\).

\begin{claim}[AGL, Lemma~3.2 in this notation]\label{claim:adaptive-to-nonadaptive}
Except with probability at most \(\exp(-4m+2)\), for every
\(\nu\in\mathcal Q\) such that $\|\nu\|_{\infty}\le k/b$ and every \(j\le t\),
\[
V_{j-1}^{\nu}\ge \frac{100km}{b}
\qquad\Longrightarrow\qquad
X_{j-1}^{\nu}\ge \frac12 V_{j-1}^{\nu}.
\]
\end{claim}

\begin{proof}
Fix \(\nu\in\mathcal Q\). From the definitions of \(x_j^\nu\) and
\(v_j^\nu\),
\[
0 \le x_j^\nu \le k/b,
\qquad
v_j^\nu = \mathbb E[x_j^\nu \mid \mathcal F_{j-1}],
\]
Lemma~\ref{lem:agl-prop-2.1} to the sequence \((x_j^\nu)\) with
threshold \(h=100km/b\), and using \(\|\nu\|_\infty\le k/b\) to bound
\(h/(20\|\nu\|_\infty)\ge 5m\), gives
\[
\Pr\!\left[X_{j-1}^\nu\le V_{j-1}^\nu/2 \text{ and }
V_{j-1}^\nu\ge \frac{100km}{b}\ \text{for some } j\le t\right]
\le \exp(-5m+2).
\]
Taking a union bound over \(|\mathcal Q|\le 2^m\) gives total failure
probability at most \(2^m\cdot\exp(-5m+2)\le\exp(-4m+2)\), as
claimed.
\end{proof}

We now prove the deterministic lower bound on the predictable quantities
\(V_{j-1}^{Q_j}\).  

\begin{claim}[Modified Claim~3.3]\label{lem:V lower bound}
Assume \(\lambda\le b\), \(\lambda>\sqrt{1000tkm}\), and \(m\ge1\).  On the event
\[
\mathcal T\ge\lambda
\qquad\text{and}\qquad
\sum_{j=1}^t X_{j-1}^{Q_j}<\frac{\lambda^2}{20b},
\]
we have
\[
\sum_{j=1}^t V_{j-1}^{Q_j}\ge \frac{\lambda^2}{3b}.
\]
\end{claim}

\begin{proof}
Define
\[
\rho:=\sum_{j=1}^t\sum_{i\in B} \tilde Q_j(i).
\]
Since \(\tilde Q_j\le Q_j\) pointwise,
\[
\begin{aligned}
\sum_{j=1}^t V_{j-1}^{Q_j}
&=
\sum_{j=1}^t\sum_{r=1}^{j-1}\sum_{i=1}^n \tilde Q_r(i)Q_j(i) \\
&\ge
\sum_{i\in B}\sum_{r<j\le t}\tilde Q_r(i)\tilde Q_j(i) \\
&=
\frac12\sum_{i\in B}
\left[
\left(\sum_{j=1}^t\tilde Q_j(i)\right)^2
-
\sum_{j=1}^t\tilde Q_j(i)^2
\right].
\end{aligned}
\]
For the positive term, Cauchy--Schwarz gives
\[
\sum_{i\in B}
\left(\sum_{j=1}^t\tilde Q_j(i)\right)^2
\ge
\frac1b
\left(\sum_{i\in B}\sum_{j=1}^t\tilde Q_j(i)\right)^2
=
\frac{\rho^2}{b}.
\]
For the negative term, using \(\tilde Q_j(i)\le Q_j(i)\le k/b\),
\[
\sum_{i\in B}\sum_{j=1}^t \tilde Q_j(i)^2
\le
\frac{k}{b}\sum_{i\in B}\sum_{j=1}^t \tilde Q_j(i)
=
\frac{k\rho}{b}.
\]
Therefore
\[
\sum_{j=1}^t V_{j-1}^{Q_j}
\ge
\frac{\rho(\rho-k)}{2b}.
\]

For each \(j\),
\[
\sum_{i\in B} \tilde Q_j(i)
=
\sum_{i\in B} Q_j(i)\mathbf 1\{K_{j-1}(i)=0\}
=
Q_j(B)-X_{j-1}^{Q_j}.
\]
Hence
\[
\rho
=
\mathcal T-\sum_{j=1}^t X_{j-1}^{Q_j}.
\]
On the event in the claim, the assumption \(\lambda\le b\) implies
\[
\rho
>
\lambda-\frac{\lambda^2}{20b}
\ge
\frac{19}{20}\lambda.
\]
Moreover, since \(\mathcal T\le t\), this event implies \(\lambda\le t\). Together with \(\lambda^2>1000tkm\) and \(m\ge1\), this gives \(k\le \lambda/1000\). Thus
\[
\sum_{j=1}^t V_{j-1}^{Q_j}
\ge
\frac{\rho(\rho-k)}{2b}
\ge
\frac{\lambda^2}{3b}.
\]
\end{proof}

\paragraph{Completing the proof.}
It remains to use Claim~\ref{claim:adaptive-to-nonadaptive} in order to relate the above
lower bound on \(\sum_{j=1}^t V_{j-1}^{Q_j}\) to the desired lower bound on
\(\sum_{j=1}^t X_{j-1}^{Q_j}\).  However, Claim~\ref{claim:adaptive-to-nonadaptive}
only applies when \(V_{j-1}^{Q_j}\) exceeds the threshold \(100km/b\).

The key observation is that the indices \(j\) for which \(V_{j-1}^{Q_j}\) is
above this threshold already contribute a substantial portion of the total sum.
Since \(\lambda^2>1000tkm\),
\[
\sum_{j=1}^{t} V_{j-1}^{Q_j}
\mathbf 1_{\{V_{j-1}^{Q_j}\le 100km/b\}}
\le
t\cdot\frac{100km}{b}
\le
\frac{\lambda^2}{10b}.
\]
It follows that
\[
\sum_{j=1}^{t} V_{j-1}^{Q_j}
\mathbf 1_{\{V_{j-1}^{Q_j}>100km/b\}}
\ge
\frac{\lambda^2}{3b}-\frac{\lambda^2}{10b}
\ge
\frac{\lambda^2}{10b}.
\]
Finally, by Claim~\ref{claim:adaptive-to-nonadaptive}, except with probability
\(\exp(-4m+2)\), for every such \(j\) we have
\(X_{j-1}^{Q_j}\ge \frac12 V_{j-1}^{Q_j}\).  Hence
\[
\sum_{j=1}^t X_{j-1}^{Q_j}
\ge
\frac12
\sum_{j=1}^{t} V_{j-1}^{Q_j}
\mathbf 1_{\{V_{j-1}^{Q_j}>100km/b\}}
\ge
\frac{\lambda^2}{20b}.
\]

Thus the event in Lemma~\ref{lem:X-lower-bound} can occur only on the
exceptional event of Claim~\ref{claim:adaptive-to-nonadaptive}, whose
probability is at most \(\exp(-4m+2)\). This proves
Lemma~\ref{lem:X-lower-bound}.
\end{proof}
By the preceding concentration estimate and Lemma~\ref{lem:X-lower-bound}, we have
\[
\begin{aligned}
&\Pr\!\left(
\mathcal T\ge \lambda,\;
\mathrm{Col}_1(t)<\frac{\lambda^2}{40b}
\right)\\
&\qquad\le
\Pr\!\left(
\mathrm{Col}_1(t)<\frac{\lambda^2}{40b},\
\sum_{j=1}^t X_{j-1}^{Q_j}\ge\frac{\lambda^2}{20b}
\right)
+\Pr\!\left(
\mathcal T\ge\lambda,\
\sum_{j=1}^t X_{j-1}^{Q_j}<\frac{\lambda^2}{20b}
\right)\\
&\qquad\le
\exp\!\left(-\frac{\lambda^2}{400b}+2\right)+\exp(-4m+2).
\end{aligned}
\]

\bibliographystyle{alpha}   
\bibliography{references}   
\end{document}